\documentclass[11pt]{article}
\usepackage[letterpaper,margin=1in]{geometry}
\usepackage[T1]{fontenc}
\usepackage{lmodern,amsmath,amssymb,amsthm,mathtools,microtype}
\usepackage{authblk}
\usepackage[colorlinks=true,linkcolor=blue,citecolor=blue,urlcolor=blue]{hyperref}
\usepackage[capitalise]{cleveref}
\usepackage{braket}
\newtheorem{theorem}{Theorem}[section]
\newtheorem{lemma}[theorem]{Lemma}
\newtheorem{claim}[theorem]{Claim}
\newtheorem{proposition}[theorem]{Proposition}
\newtheorem{corollary}[theorem]{Corollary}
\newtheorem{definition}{Definition}[section]
\newtheorem{remark}{Remark}[section]
\newcommand{\F}{\mathbb F}
\newcommand{\C}{\mathbb C}
\newcommand{\E}{\mathbb E}

\newcommand{\En}{\mathcal E}

\newcommand{\Poly}{\operatorname{Poly}}
\newcommand{\Tr}{\operatorname{Tr}}
\newcommand{\rank}{\operatorname{rank}}

\newcommand{\dist}{\operatorname{dist}}
\newcommand{\Dec}{\operatorname{Dec}}

\newcommand{\op}{\mathrm{op}}

\newcommand{\inv}{\mathrm{inv}}
\newcommand{\idem}{\mathrm{idem}}
\newcommand{\tr}{\mathrm{tr}}
\newcommand{\eval}{\mathrm{eval}}

\newcommand{\plane}{\mathrm{plane}}
\newcommand{\lineerr}{\mathrm{line}}
\newcommand{\sync}{\mathrm{sync}}

\newcommand{\comm}{\mathrm{comm}}

\newcommand{\eps}{\varepsilon}
\newcommand{\one}{\mathbf1}
\newcommand{\T}{\mathcal{T}}
\newcommand{\Id}{\mathcal{I}}
\newcommand{\calP}{\mathcal{P}}

\usepackage[dvipsnames]{xcolor}

\DeclarePairedDelimiter{\abs}{\lvert}{\rvert}
\DeclarePairedDelimiter{\norm}{\lVert}{\rVert}

\title{Quantum soundness of low-degree testing}
\author[1]{Zhengfeng Ji}
\author[1]{Xingjian Li}
\author[2]{Thomas Vidick}
\author[1]{Ziyi Xie}
\affil[1]{Tsinghua University}
\affil[2]{\'Ecole Polytechnique F\'ed\'erale de Lausanne (EPFL)}
\date{\today}

\begin{document}

\maketitle

\begin{abstract}
  Low-degree testing is a cornerstone of probabilistically checkable proofs and
multiprover interactive proofs. Against entangled provers who may share states
of unbounded dimension and perform noncommuting measurements, establishing
dimension-independent quantum soundness for classical total-degree tests has
been a longstanding challenge. We prove a linear, dimension-independent quantum
soundness bound for the two-player plane-versus-point test for polynomials of
total degree at most $d$ over $\mathbb{F}_q^m$. Whenever $q \ge \gamma d$ for a
sufficiently large absolute constant $\gamma$, every finite-dimensional
entangled strategy with rejection probability $\varepsilon$ admits a single
polynomial-valued POVM on one prover's original space with decoding error at
most $C\varepsilon$, where $C$ is a universal constant.

Our proof centers on a general assignment-rounding theorem for
tracial strategies, built via a noncommutative analogue of Kun's expander
decomposition. The theorem rounds nearly consistent local measurements into one global
measurement, and with classical low-degree correction gives weak
soundness for tracial strategies. We further lift the rsult to arbitrary shared states and
upgrade to linear soundness via semidefinite-programming duality. 
As
consequences, our result recovers the constant-gap NP-hardness of two-player
entangled games and three-player entangled XOR games, and supplies the
dimension-independent low-degree ingredient for logarithmic-question quantum
self-testing.
\end{abstract}

\clearpage
\tableofcontents
\clearpage

\section{Introduction}\label{sec:intro}

A low-degree test checks whether local answers are consistent with a
single global low-degree polynomial.
In the classical setting, a prover's point answers define a function
$f:\F_q^m\to\F_q$.
The verifier compares the value of $f$ at a random point with a low-degree
polynomial supplied on a random line or plane containing that point, and
soundness relates the rejection probability to the distance from $f$ to the
nearest global low-degree polynomial.
This local-to-global principle underpins algebraic constructions of interactive
proofs and probabilistically checkable proofs (PCPs), where a proof is encoded
by polynomial evaluations and tested for proximity to a valid encoding before
local constraints are checked.
Babai, Fortnow, and Lund~\cite{babaiNondeterministicExponential1991} used
multilinearity testing to prove $\mathrm{MIP}=\mathrm{NEXP}$, characterizing the
power of classical multiprover interactive proofs.
Arora and Safra~\cite{aroraProbabilisticChecking1998} and Arora, Lund,
Motwani, Sudan, and Szegedy~\cite{aroraProofVerification1998} then established
the PCP theorem using low-degree testing as a core building block.

Subsequent classical work sharpened these tests along several quantitative
dimensions.
Polishchuk and Spielman~\cite{polishchukNearlyLinearSizeHolographic1994} used
low-degree testing in nearly linear-size proof constructions.
Friedl and Sudan~\cite{friedlSomeImprovementsTotal2013} established total-degree
correction bounds for line tests once the field size is at least a sufficiently
large constant multiple of the degree.
Raz and Safra~\cite{razSubconstantError1997} introduced a plane-based test with
subconstant soundness error, Arora and Sudan~\cite{aroraImprovedLowDegree1997}
gave a low-acceptance analysis of the random-line test, and Moshkovitz and
Raz~\cite{moshkovitzTwoQueryPCP2008} built two-query PCPs with almost-linear
proof length and subconstant soundness error using low-degree encodings and
composition.

In the entangled-prover model, a classical verifier interacts with provers who
may share an entangled state and produce answers by performing local
measurements.
Because entanglement generates correlations beyond shared classical randomness,
classical soundness does not carry over automatically.
Any quantum analysis must handle Hilbert spaces of unbounded dimension and
replace classical answer functions with measurement operators that need not
commute.
In particular, point measurements for different questions can be incompatible,
so even formulating quantum soundness requires care.
Following prior work, we ask that any strategy passing the test with high
probability admit a single global measurement outputting a low-degree polynomial
whose evaluations agree with the point measurements with high probability.

Quantum soundness of low-degree tests has played a central role in
characterizing the power of entangled-prover interactive proofs.
Ito and Vidick~\cite{itoMultiproverInteractive2012} proved quantum soundness for
a three-prover multilinearity test, establishing
$\mathrm{NEXP}\subseteq\mathrm{MIP}^*$.
Natarajan and Wright~\cite{natarajanWrightNEEXP2019} later proved
$\mathrm{NEEXP}\subseteq\mathrm{MIP}^*$ by using entanglement to delegate a
much larger classical protocol checked through a PCP\@.
Building on a customized low individual degree
test~\cite{jiQuantumSoundnessClassical2020,jiQuantumSoundnessTensor2022}, Ji et
al.~\cite{jiMIPRE2020} proved $\mathrm{MIP}^*=\mathrm{RE}$, where $\mathrm{RE}$
denotes the class of recursively enumerable languages.

For classical total-degree tests, however, the picture has remained
incomplete.
Vidick~\cite{vidickThreePlayerEntangledXOR2016} proposed a quantum soundness
analysis of the plane--point total-degree test together with applications to
hardness of approximation for entangled games, but his
erratum~\cite{vidickErratum2020} identified a gap in the consolidation step,
invalidating that proof and the hardness results depending on it.
To recover a sound low-degree test for complexity applications, Ji et
al.~\cite{jiQuantumSoundnessClassical2020,jiQuantumSoundnessTensor2022} proved a
weaker theorem for a two-player low individual degree test by adding a
diagonal-lines subtest absent from the classical test.
Recently, Fu, Yu, and Zhao~\cite{fuYuZhaoDiagonalLines2026} showed that this
addition is necessary, as the axis-parallel lines test and self-consistency test
alone do not yield quantum soundness.
In a second work, the same authors~\cite{fuYuZhao2026TotalDegree} showed that
the two-player low individual degree test is in fact a total-degree test, but
with soundness error depending polynomially on the dimension $m$.
This leaves open whether the classical plane--point total-degree test itself
enjoys a dimension-independent, linear quantum soundness bound.

In this paper, we answer this question affirmatively.
For the two-player plane--point test of total degree at most $d$ over $\F_q^m$,
whenever $q\ge\gamma d$ for a sufficiently large absolute constant $\gamma$,
every finite-dimensional strategy with rejection probability $\varepsilon$
admits a single polynomial-valued POVM whose decoding error is at most
$C\varepsilon$.
Here $C$ is a universal constant, independent of the field size $q$, dimension
$m$, degree $d$, Hilbert-space dimensions, and strategy.
Formal definitions and theorem statements appear in the next subsection.
Our proof is modular and separates two concerns.
We isolate weak soundness, which asks only that sufficiently small test
rejection force arbitrarily small decoding error, from the stronger linear error
bound; within weak soundness, we separate quantum rounding from classical
low-degree correction.
We carry out this strategy in three stages.

In the first stage, which is the most important part of our proof, we establish
weak soundness for tracial strategies.
In the synchronous-correlation framework, these strategies represent
correlations in which equal questions always receive equal answers.
Dykema and Paulsen~\cite{dykemaPaulsenSynchronous2016} studied the tracial
description of synchronous correlations and related equality of synchronous
correlation sets to Connes' embedding conjecture; this viewpoint also
simplifies the tensor-code analysis of~\cite{jiQuantumSoundnessTensor2022}.
Within this setting, we round the point measurements to a single
function-valued POVM and then apply classical low-degree correction to relabel
its outcomes by polynomials.

The centerpiece of this stage is the general assignment-rounding framework of
\cref{sec:assignment-rounding}.
For any family of PVMs $(A_a^x)_a$ indexed by $x\sim\mu$,
\cref{thm:assignment-rounding} constructs a global function-valued POVM
$(H_f)_f$ from only the invariance error $\varepsilon_{\inv}$ and the
idempotence error $\varepsilon_{\idem}=\norm{\Phi^2-\Phi}_{\infty\to\tau}$ of
the iterated pinching channel $\Phi=\T^k$, where
$\T(Z)=\E_x\sum_a A_a^x Z A_a^x$.
To achieve error $O(\varepsilon_{\inv}+\varepsilon_{\idem}^{1/7})$ independently
of both the number of questions and the Hilbert-space dimension, we establish a
noncommutative analogue of Kun's expander
decomposition~\cite{kunSoficApproximations2019}, adapting the
projection-improvement method of Alekseev, Liu, and
Thom~\cite{alekseevSpectralGapInternality2026}.
After discarding a small exceptional subspace, we iteratively select
minimum-rank projections $P_i$ of small boundary energy and small overlap with
prior selections, then threshold $\Phi(P_i)$ to sharpen them into projections
$\Pi_i$ of comparable rank and smaller energy.
Because the $\Pi_i$ may overlap, ordinary Gram--Schmidt is unstable; we
stabilize the orthogonalization by appending a small block $\sqrt{\eta}\,I$ and
taking a QR factorization.
Decomposing the resulting effects into weighted spectral layers $\Lambda_i$
preserves both small boundary energy and an approximate local spectral gap.
Applying this gap to random-sign unitaries $V_x=\sum_a\xi_a A_a^x$ and averaging
over the signs forces each compression $\Lambda_i A_a^x\Lambda_i$ to be nearly
scalar, so grouping layers by their most likely answers produces $(H_f)_f$.
Extracting global structure from nearly consistent local measurements is
closely related to orthogonalization results, including the operator
orthogonalization lemma of Kempe and
Vidick~\cite{kempeVidickParallelRepetition2011} for parallel repetition of
entangled games and the dimension-independent orthogonalization bound of de la
Salle~\cite{delasalleOrthogonalizationPositiveOperator2022} for nearly
projective POVMs.

In \cref{sec:weak-soundness}, we show how the geometry and algebra of the
plane--point test supply both hypotheses of \cref{thm:assignment-rounding}.
Plane sampling yields a point-commutator bound controlling $\varepsilon_{\inv}$,
while the Schwartz--Zippel lemma applied to distinct plane polynomials gives a
spectral-gap estimate for the averaged plane pinching channel $\calP_s$.
Transferring this estimate to the point channel via test agreement produces a
contractive recurrence with ratio $\lambda/c\le1/2$, where $\lambda=d/q$ and
$c=(1-q^{-2})/(1-q^{-m})$, driving $\varepsilon_{\idem}$ down with
$k=\lceil\log_2(1/\varepsilon_{\tr})\rceil$ independently of $m$ and $q$.
A deterministic plane-versus-point decoder then converts $(H_f)_f$ into a
polynomial-valued POVM, completing tracial weak soundness; the same argument
extends to line-versus-point tests.

In the second stage, we transfer this weak soundness guarantee from tracial
strategies to arbitrary finite-dimensional strategies.
To do so, we use Vidick's extension of the synchronous framework to
approximately synchronous
strategies~\cite{vidickAlmostSynchronousQuantum2023}, which compares them with
mixtures of projective strategies on maximally entangled states up to
dimension-independent losses.
This yields uniform weak soundness without any restriction on the shared state.
Finally, in the third stage, we upgrade weak soundness to linear soundness via
an existing duality argument for semidefinite programs, which applies the weak
soundness guarantee at a constant target error to a filtered strategy.
Similar strategies have been used in prior work including~\cite{natarajanVidickRetracted2018,jiQuantumSoundnessClassical2020}. 

\subsection{Plane--point low-degree test and quantum soundness}
Fix a finite field $\F_q$, an integer $m\ge2$, and an integer $d\ge0$.
Let $\mathcal S$ be the set of affine two-dimensional subspaces of $\F_q^m$.
For $U=\F_q^m$ or $U\in\mathcal S$, $\Poly_d(U)$ denotes the functions
represented by polynomials of total degree at most $d$ in affine coordinates.
This definition is independent of the chosen coordinates.

The plane--point low-degree test parameterized by $(d,m,q)$ is the following
projection game:
\begin{enumerate}
  \item Choose $s\in\mathcal S$ uniformly, and then choose $x\in s$ uniformly.
  \item Send $x$ to Alice and $s$ to Bob.
        Alice returns $a\in\F_q$; Bob returns $p\in\Poly_d(s)$.
  \item Accept exactly when $a=p(x)$.
\end{enumerate}
A finite-dimensional strategy consists of a density operator $\omega$ on
$\mathcal H_A\otimes\mathcal H_B$, point POVMs $A=(A_a^x)_a$, and plane POVMs
$B=(B_p^s)_p$.
Its rejection probability is
\begin{equation}
  \varepsilon(\omega,A,B)
  =1-\E_{s\in\mathcal S}\E_{x\in s}\sum_{p\in\Poly_d(s)}
  \Tr\bigl(\omega(A_{p(x)}^x\otimes B_p^s)\bigr).
  \label{eq:test-rejection}
\end{equation}
Fix the point measurement $A=(A_a^x)_a$.
For a POVM $G=(G_g)_{g\in\Poly_d(\F_q^m)}$ on Bob's space, define its decoding
error by
\begin{equation}
  \varepsilon(G)=1-\E_{x\in\F_q^m}\sum_g
  \Tr\bigl(\omega(A_{g(x)}^x\otimes G_g)\bigr).\label{eq:decoding-error}
\end{equation}
Thus $G$ outputs a single global polynomial that can be evaluated at any point,
and soundness measures its average agreement with Alice's point answer over a
uniformly random point.
Throughout the paper, we write $\varepsilon$ for test rejection and
$\varepsilon(G)$ for the decoding error of a measurement $G$; their tracial
counterparts are denoted $\varepsilon_{\tr}$ and $\varepsilon_{\tr}(G)$.
We also set $\lambda=d/q$ and $c=(1-q^{-2})/(1-q^{-m})$ to capture code
distance and incidence geometry.
In all field-size hypotheses below, $\gamma\ge1024$ denotes a fixed absolute
constant chosen large enough for \cref{lem:classical-correction}.

\begin{theorem}[Weak soundness]\label{thm:weak-soundness-intro}
  For every $\varepsilon_0\in(0,1)$ there exists $\eta=\eta(\varepsilon_0)>0$
  with the following property.
  For every $m\ge2$, $d\ge0$, and finite field $\F_q$ with $q\ge\gamma d$, every
  finite-dimensional strategy $(\omega,A,B)$ satisfying
  $\varepsilon(\omega,A,B)\le\eta$ admits a POVM
  $G=(G_g)_{g\in\Poly_d(\F_q^m)}$ on Bob's original space achieving decoding
  error $\varepsilon(G)\le\varepsilon_0$.
  The threshold $\eta$ is independent of $q,m,d$, the Hilbert-space dimensions,
  and the strategy.
\end{theorem}

\begin{theorem}[Strong soundness]\label{thm:strong-soundness-intro}
  There exists an absolute constant $C$ such that the function $\eta$ in
  \cref{thm:weak-soundness-intro} can be chosen as
  $\eta(\varepsilon_0)=\varepsilon_0/C$.
  More precisely, for every $m\ge2$, $d\ge0$, $q\ge\gamma d$, and every strategy
  $(\omega,A,B)$ with rejection probability
  $\varepsilon=\varepsilon(\omega,A,B)$, there is a POVM
  $G=(G_g)_{g\in\Poly_d(\F_q^m)}$ such that $\varepsilon(G)\le C\varepsilon$.
  If $0<\eta_0\le1$ is a threshold in \cref{thm:weak-soundness-intro} for
  target error $1/2$, one may take $C=2^{20}\eta_0^{-2}$.
\end{theorem}

\subsection{Concurrent work}
While preparing this manuscript, we learned of the independent work of Fu, Yu,
Zhang, and Zhao~\cite{fuYuZhangZhaoLinMipRe2026} proving
$\mathrm{LIN\text{-}MIP}^*=\mathrm{RE}$.
As a key ingredient in their reduction, they establish a linear quantum
soundness bound for the two-player line-versus-point total-degree test for
tracial strategies.

Our results and proof techniques differ from theirs in several respects.
First, \cref{thm:strong-soundness-intro} establishes linear quantum soundness
directly for arbitrary finite-dimensional entangled strategies, including
mixed and non-maximally entangled shared states, and produces a global
polynomial POVM on Bob's original space without passing to a maximally
entangled state.
Such an arbitrary-state decoding guarantee is essential for applications such as
quantum low-degree self-testing (\cref{sec:quantum-self-testing}).
Second, their low-degree soundness proof is existential and highly relies on the structure of line intersections, using proof by contradiction. This results in a non-explicit soundness constant in their bound.
By contrast, our proof is constructive and tracks explicit constants through stages of our argument.
Finally, although we present our proof for the plane-versus-point test in this version of our manuscript, our
quantum analysis relies only on the pair-sampling law and the
Schwartz--Zippel bound, and therefore applies equally to the
line-versus-point test when paired with classical line-versus-point
decoding~\cite{friedlSomeImprovementsTotal2013}. We also expect it to extend to much general settings.
\section{Preliminaries}

All Hilbert spaces in this paper are finite dimensional. A positive
operator-valued measure, or POVM, is a finite family $(M_a)_a$ of positive
operators satisfying $\sum_aM_a=I$. It is a projective measurement, or PVM, if
every $M_a$ is a projection; its distinct members are then orthogonal. A
submeasurement satisfies the weaker condition $\sum_aM_a\le I$. We call $Z$ a
contraction if $\norm{Z}_{\op}\le1$. On $M_D(\C)$, write
\begin{equation*}
  \tau(X)=\frac{\Tr X}D,\quad\langle X,Y\rangle=\tau(X^*Y),\quad
  \norm{X}_\tau^2=\tau(X^*X),\quad\norm{X}_F^2=\Tr(X^*X).
\end{equation*}
The tracial arguments use $\norm{\cdot}_\tau$. For arbitrary shared states,
we use vector norms, or equivalently Frobenius norms under vectorization. For rectangular matrices built from
$D$-dimensional blocks, $\norm{\cdot}_\tau^2$ still means the ordinary squared
Frobenius norm divided by the original $D$. In particular, its normalization
does not change when additional block rows or columns are introduced. We write
$[X,Y]=XY-YX$. The letter $C$ denotes an absolute constant whose value may
increase between estimates.

\subsection{Nonlocal games}
For finite question sets $\mathcal X,\mathcal Y$ and answer sets
$\mathcal A,\mathcal B$, a two-player nonlocal game specifies a distribution
on question pairs and an acceptance predicate on $(x,y,a,b)$.
A finite-dimensional quantum strategy consists of a shared density operator
$\omega$ on $\mathcal H_A\otimes\mathcal H_B$ and local POVMs
$A^x=(A_a^x)_a$, $B^y=(B_b^y)_b$, with answer probabilities
\[
 \Pr[a,b \,|\, x,y]=\Tr\bigl(\omega(A_a^x\otimes B_b^y)\bigr).
\]
The strategy is projective when all these POVMs are PVMs.

Fix orthonormal bases and use the vectorization convention
\[
 \operatorname{vec}(Z)=\sum_{i,j}Z_{ij}|i\rangle|j\rangle,\qquad
 (A\otimes B)\operatorname{vec}(Z)=\operatorname{vec}(AZB^{\mathsf T}).
\]
Thus Bob's operators are transposed when represented on Alice's reference space.

\begin{definition}[Tracial strategy]\label{def:tracial-strategy}
We use the finite-dimensional specialization of the synchronous-strategy
formulation in~\cite[Section~1.1]{jiQuantumSoundnessTensor2022}.
A tracial strategy $\mathsf S_{\tr}=(\tau,\{M^x\}_{x\in\mathcal X})$
on $\mathcal H=\C^D$ consists of the normalized trace $\tau=\Tr/D$ and,
for every question $x$, a PVM $M^x=(M_a^x)_{a\in\mathcal A}$ on $\mathcal H$.
Its answer probabilities are
\[
 \Pr[a,b \,|\, x,y]=\tau(M_a^xM_b^y).
\]
Equivalently, the players share
$|\Phi_D\rangle=D^{-1/2}\operatorname{vec}(I)$ and use the physical
measurements $M^x$ and $(M^y)^{\mathsf T}$, respectively.
\end{definition}

\begin{definition}[Symmetric projective strategy]\label{def:symmetric-projective-strategy}
Following~\cite[Definition~2.3]{vidickAlmostSynchronousQuantum2023},
suppose both players have question set $\mathcal X$ and answer set $\mathcal A$.
A symmetric projective strategy is specified by one space $\mathcal H=\C^D$,
a state
\[
 \begin{gathered}
 \rho=\sum_{i=1}^D\lambda_i|i\rangle\langle i|,\qquad
 \lambda_i\ge0,\qquad\Tr\rho=\sum_{i=1}^D\lambda_i=1,\\
 |\psi_\rho\rangle=\operatorname{vec}(\rho^{1/2})
 =\sum_{i=1}^D\sqrt{\lambda_i}|i\rangle|i\rangle,
 \end{gathered}
\]
and PVMs $M^x=(M_a^x)_a$ on $\mathcal H$.
Alice uses $M^x$, and Bob uses $(M^x)^{\mathsf T}$ on the same question;
the transpose is taken in the displayed Schmidt basis. We write
$\mathsf S=(|\psi_\rho\rangle,\{M^x\}_x)$. Its correlations satisfy
\[
 \Pr[a,b \,|\, x,y]
 =\langle\psi_\rho|M_a^x\otimes(M_b^y)^{\mathsf T}|\psi_\rho\rangle
 =\Tr(M_a^x\rho^{1/2}M_b^y\rho^{1/2}).
\]
 The tracial strategy above is the
special case $\rho=I/D$.
\end{definition}

It suffices to consider symmetric projective strategies for our game,
since we can treat the two players symmetrically by randomly choosing Alice and Bob,
and we can always purify the shared state and dilate the POVMs to PVMs, as shown in the following theorem.
\begin{theorem}[Naimark Dilation~{\cite[Theorem~5.1]
  {jiQuantumSoundnessClassical2020}}]\label{thm:naimark-dilation}
  Let $\ket{\psi}\in\mathcal H_A\otimes\mathcal H_B$ be a state, and let
  $A^x={(A_a^x)}_{a\in\mathcal A}$ and $B^y={(B_b^y)}_{b\in\mathcal B}$ be
  submeasurements on $\mathcal H_A$ and $\mathcal H_B$, respectively, for
  $x\in\mathcal X$ and $y\in\mathcal Y$.
  There exist ancillary spaces $\mathcal H_{A_{\mathsf{aux}}}$ and
  $\mathcal H_{B_{\mathsf{aux}}}$, a product state
  \begin{equation*}
    \ket{\mathsf{aux}}
    =\ket{\mathsf{aux}_A}\otimes\ket{\mathsf{aux}_B}
    \in\mathcal H_{A_{\mathsf{aux}}}\otimes
    \mathcal H_{B_{\mathsf{aux}}},
  \end{equation*}
  and projective submeasurements $\widehat A^x={(\widehat A_a^x)}_a$ and
  $\widehat B^y={(\widehat B_b^y)}_b$ on
  $\mathcal H_A\otimes\mathcal H_{A_{\mathsf{aux}}}$ and
  $\mathcal H_B\otimes\mathcal H_{B_{\mathsf{aux}}}$, respectively, such that
  \begin{equation}
    \bra{\widehat\psi}\widehat A_a^x\otimes\widehat B_b^y
      \ket{\widehat\psi}
    =\bra{\psi}A_a^x\otimes B_b^y\ket{\psi}
    \label{eq:naimark-correlations}
  \end{equation}
  for all $x,y,a,b$, where
  $\ket{\widehat\psi}=\ket{\psi}\otimes\ket{\mathsf{aux}}$ with tensor
  factors grouped by player.
  If $A^x$ and $B^y$ are POVMs, then $\widehat A^x$ and $\widehat B^y$ can
  be chosen to be PVMs.
\end{theorem}

\begin{definition}[State-dependent distance]
  \label{def:state-dependent-distance}
  Let $\mathcal X$ be a finite set and $\mu$ a distribution on $\mathcal X$. Let $\ket{\psi}\in\mathcal H$ be a quantum
  state, and for all $x\in\mathcal X$, $\{M^x_a\}$ and $\{N^x_a\}$ be two POVMs on $\mathcal H$. We say that $\{M^x_a\}$ and $\{N^x_a\}$ 
  are $\delta$-close on state $\ket{\psi}$ with respect to distribution $\mu$ if
  \begin{align*}
    \E_{x\sim\mu}\sum_a\norm{(M^x_a-N^x_a)\ket{\psi}}^2\leq O(\delta).
  \end{align*}
  and we write $M^x_a\approx_\delta N^x_a$ to denote this when $\mu$ and $\ket{\psi}$ are clear from context.
\end{definition}

For the point--plane test, we use a common question set by tagging point and
plane questions, and embed the answer sets in one alphabet by adding zero
projections. Write $A^x$ and $B^s$ for the point and plane PVMs; Bob's
physical plane PVM is $((B_p^s)^{\mathsf T})_p$. Their correlations are
$\Tr(A_a^x\rho^{1/2}B_p^s\rho^{1/2})$, or $\tau(A_a^xB_p^s)$ in the tracial
case. Likewise, a reference global polynomial measurement $G=(G_g)_g$ denotes
the physical Bob POVM $(G_g^{\mathsf T})_g$ throughout the following proofs.

\subsection{Low degree test}
In this section, we introduce several basic facts about polynomials and uniform affine planes.
\begin{definition}[Low-degree tests]
    The $(d,m,q)$ low-degree test is the following game between a referee and
    two entangled players.
    \begin{enumerate}
        \item Choose a random point $x\in \F_q^m$ and a random affine plane $s\subseteq \F^m_q$ that contains $x$.
        \item The referee randomly sends $x$ to one player and $s$ to another player. 
        \item The first player returns an answer $a\in \F_q$ and the second player returns a bivariate polynomial $p$ of total degree at most $d$ defined on $s$.
        \item The verifier accepts if and only if $a=p(x)$.
    \end{enumerate}
\end{definition}

% --------------------------------------------------------------
Throughout the proof, put
\[
 \lambda=\frac dq,\qquad c=\frac{1-q^{-2}}{1-q^{-m}}.
\]
%  Under the assumptions of
% the main theorems, $3/4\le c\le1$ and $\lambda/c\le1/768$.
\begin{lemma}[Schwartz-Zippel Lemma]
\label{lem:schwartz-zippel}
If $p$ and $p'$ are distinct polynomials of total degree at most $d$ on an affine
plane $s$, then
\[
 \Pr_{x\in s}[p(x)=p'(x)]\le\lambda.
\]
\end{lemma}

The following lemma shows that uniformly sampling two points on a random affine plane is close to 
uniformly sampling two points in the whole space.
\begin{lemma}
\label{lem:plane-sampling}
Let $\mu$ be the uniform distribution on $\F_q^m$, and let $\mu_s$ be the
uniform distribution on an affine plane $s$. If $s$ is chosen uniformly among
affine planes, then
\begin{equation}
  \E_s\mu_s^{\otimes2}=c\mu^{\otimes2}+(1-c)\operatorname{diag}(\mu),
  \label{eq:plane-point-pair-law}
\end{equation}
where $\operatorname{diag}(\mu)$ samples $x\sim\mu$ and returns $(x,x)$.
In particular, either one-point marginal is $\mu$.
\end{lemma}
\begin{proof}
By the symmetry of the uniform affine distribution, we have $\E_s\mu_s=\mu$, and every pair of distinct points $(x,y),x\neq y$ 
is sampled with the same probability, thus $\E_s\mu_s^{\otimes2}$ has the
decomposition as shown in~\cref{eq:plane-point-pair-law}.
For each plane $s$, the probability that the two points are equal is $1/q^2$.
This gives the following equality by taking expectation over $s$.
\begin{align*}
    1/q^2=\E_s\Pr[(x,x)\leftarrow \mu_s^{\otimes2}]=c/q^m+1-c.
\end{align*}
This gives $c=(1-q^{-2})/(1-q^{-m})$.
\end{proof}

\subsection{Pinching channels}
We write $\Id$ for the identity channel, $\Id(Z)=Z$.
For a PVM $(P_a)_a$, its pinching map is $\mathcal P(Z)=\sum_aP_aZP_a$.
It is a unital, trace preserving, and completely positive map. As an operator on the
Hilbert space $L^2(\tau)$, it is an orthogonal projection. 
% Consequently, an
% average of pinching maps is a self-adjoint positive contraction on $L^2(\tau)$,
% as well as a contraction in operator norm. Inequalities between these self-adjoint
% maps will always mean Hilbert-space operator inequalities on $L^2(\tau)$.

For a linear map $\Lambda:M_D(\C)\to M_D(\C)$, define
\begin{equation*}
  \norm{\Lambda}_{\infty\to\tau}
  =\sup_{\norm{Z}_{\op}\le1}\norm{\Lambda(Z)}_\tau.
\end{equation*}
\begin{lemma}[Pinching identities]
\label{lem:pinch-identities}
For any matrix $Z$ and PVM $(P_a)_a$,
\begin{equation}
  \sum_a\norm{[Z,P_a]}_\tau^2=2\norm{Z-\mathcal P(Z)}_\tau^2
  =2\langle Z,(\Id-\mathcal P)Z\rangle\le2\norm{Z}_\tau^2.
  \label{eq:pinching-commutator}
\end{equation}
If $(Q_a)_a$ is another PVM with the same answer set and pinching map
$\mathcal Q$, then every $Z$ with $\norm{Z}_{\op}\le1$ satisfies
\begin{equation}
  \norm{(\mathcal P-\mathcal Q)(Z)}_\tau\le2\left(\sum_a\norm{P_a-Q_a}_\tau^2
  \right)^{1/2}.\label{eq:pinching-perturbation}
\end{equation}
\end{lemma}
\begin{proof}
Expanding the commutators and using $\sum_aP_a=I$ gives
$2\norm{Z}_\tau^2-2\norm{\mathcal P(Z)}_\tau^2$. Since $\mathcal P$ is an
orthogonal projection, this is the middle expression in
\cref{eq:pinching-commutator}.
As a consequence, $\norm{\mathcal P(Z)}_\tau\leq\norm{Z}_\tau$, so
$\mathcal P$ is a contraction.

For the comparison, write
\[
 (\mathcal P-\mathcal Q)(Z)=\sum_a(P_a-Q_a)ZP_a+\sum_aQ_aZ(P_a-Q_a).
\]
The summands in the first sum have orthogonal right supports, and those in the
second have orthogonal left supports. Each sum therefore has squared
Hilbert--Schmidt norm at most $\sum_a\norm{P_a-Q_a}_\tau^2$, because $Z$ is a
contraction. The triangle inequality proves \cref{eq:pinching-perturbation}.
\end{proof}

\subsection{Energy of spectral cuts}

For a mixed-unitary channel $\Phi(Z)=\E_U UZU^*$, define the Dirichlet energy
of an operator $Z$ by
\begin{equation}
  \En(Z)=\tfrac12\operatorname{Re}\langle Z,(\Id-\Phi)Z\rangle_\tau
  =\tfrac14\E_U\norm{[U,Z]}_\tau^2.
  \label{eq:dirichlet-energy}
\end{equation}

\begin{lemma}[Spectral cuts]%
  \label[lemma]{lem:spectral-cuts}% chktex 10
  Let $0\leq A\leq I$ and set $E_t=\one_{[t,1]}(A)$ for $t\in[0,1]$.
  Then
  \begin{equation*}
    \int_0^1 2t\,\En(E_t)\,dt
    \leq\norm{A}_\tau\sqrt{\En(A)}.
  \end{equation*}
\end{lemma}
\begin{proof}
  In an eigenbasis of $A$, write $\lambda_p\in[0,1]$ for its eigenvalues and
  set $c_{pq}=\E_U|U_{pq}|^2/(4\dim\mathcal H)$.
  Expanding the commutator in this basis gives
  \begin{equation*}
    \En(A)=\sum_{p,q}c_{pq}{(\lambda_p-\lambda_q)}^2,\qquad
    \En(E_t)=\sum_{p,q}c_{pq}{(\one_{\lambda_p\geq t}
    -\one_{\lambda_q\geq t})}^2.
  \end{equation*}
  For each pair $(p,q)$, the squared difference equals $1$ on
  $(\min(\lambda_p,\lambda_q),\max(\lambda_p,\lambda_q)]$ and $0$ elsewhere,
  so integrating $2t$ over $t\in[0,1]$ yields $|\lambda_p^2-\lambda_q^2|$.
  Applying the Cauchy--Schwarz inequality gives
  \begin{align*}
    \int_0^1 2t\,\En(E_t)\,dt
    &=\sum_{p,q}c_{pq}|\lambda_p^2-\lambda_q^2|\\
    &=\sum_{p,q}c_{pq}|\lambda_p-\lambda_q|(\lambda_p+\lambda_q)\\
    &\leq\sqrt{\En(A)}
      {\left(\sum_{p,q}c_{pq}{(\lambda_p+\lambda_q)}^2\right)}^{1/2}.
  \end{align*}
  The last sum is at most $\tau(A^2)=\norm{A}_\tau^2$ since
  ${(\lambda_p+\lambda_q)}^2\leq2(\lambda_p^2+\lambda_q^2)$ and each row and
  column of $(c_{pq})$ sums to $1/(4\dim\mathcal H)$.
\end{proof}

The lemma can be viewed as the matrix generalization of the Cheeger inequality for graphs. 
By Birkhoff--von Neumann theorem, the random walk operator $P$  of a regular graph can be decomposed as a convex combination of permutation matrices $P=\E_\Pi[\Pi]$. Setting $\Phi(Z)=\E_\Pi[\Pi Z\Pi^*]$ and restricting to diagonal matrices
$A=\operatorname{diag}(f)$ recovers the classical Cheeger inequality.

\subsection{Stability of matrix factors}\label{sec:matrix-factor-stability}

We introduce several matrix stability results for the sake of our analysis. 

For a matrix $X$ with full column rank, write $X=Q_X R_X$ for its QR
factorization, with $Q_X^*Q_X=I$ and $R_X$ upper triangular with positive
diagonal. 
\begin{lemma}[QR factor stability]\label{lem:qr-stability}
For complex matrices $X,Y$ with full column rank,
if every matrix $X(t)=(1-t)X+tY,t\in[0,1]$ on the line segment from $X$ to $Y$ has smallest
singular value at least $s>0$, then
\begin{equation*}
  \norm{Q_X-Q_Y}_F\leq\frac{\sqrt{2}}{s}\norm{X-Y}_F.
\end{equation*}
\end{lemma}
\begin{proof}
  The proof follows from the work by Chang, Paige, and Stewart~\cite[proof of Theorem~3.2]{changPaigeStewartQR1997}. The authors show that for real matrices $X$ and $Y$, the QR decomposition of the line segment $X(t)=Q(t)R(t)$ satisfies
  \begin{equation*}
   \norm{\dot Q(t)}_F\leq\sqrt{2}\norm{\dot X(t)}_F/\sigma_{\min}(X(t)).
  \end{equation*}
  Taking integral over $t\in[0,1]$ gives \begin{equation*}
    \norm{Q_X-Q_Y}_F\leq\int_0^1\norm{\dot Q(t)}_Fdt\leq\sqrt{2}\int_0^1\norm{\dot X(t)}_F/\sigma_{\min}(X(t))dt\leq\frac{\sqrt{2}}{s}\norm{X-Y}_F.
  \end{equation*}
  For complex matrices, we can represent each complex entry by a real $2\times2$ matrix. This preserves the QR factors, repeats each singular value twice, and multiplies both Frobenius norms by $\sqrt{2}$.
\end{proof}

The following lemma by Araki and Yamagami~\cite[Theorem~1]{arakiInequalityHilbertSchmidt1981} provides a stability result for the absolute value of rectangular matrices.
\begin{lemma}[Araki--Yamagami inequality]
  \label{lem:AY-ineq}
  For rectangular matrices $C,D$ of the same size, let $|C|=\sqrt{C^*C}$.
  Then
\begin{equation*}
  \norm{|C|-|D|}_F\leq\sqrt{2}\,\norm{C-D}_F.
\end{equation*}
\end{lemma}

\section{Assignment Rounding}
\label{sec:assignment-rounding}

The goal of this section is to ``round'' a collection of point measurements $\{A^x_a\}$ that satisfy certain assumptions to a global POVM $\{H_f\}$. The two assumptions concern (i) the near-idempotence of the mixed-unitary channel 
  \begin{equation}\label{eq:def-phi}
    \T(Z)=\E_{x\sim\mu}\sum_a A_a^x Z A_a^x,\qquad \Phi=\T^k,
  \end{equation}
	and (ii) the energy 
\[ \E_x \sum_a \mathcal E (A^x_a)\;,\]
where $\mathcal E$ is defined from $\Phi$ as in~\eqref{eq:dirichlet-energy}. We will later show that both quantities can be bounded as a function of the strategy's failure probability in
\cref{eq:invariance-bound,eq:idempotence-bound}.

\begin{theorem}[Assignment rounding]\label{thm:assignment-rounding}
  Let $k\geq1$, let $\mathcal X,\mathcal A$ be finite sets, and let $\mu$ be
  a probability distribution on $\mathcal X$. For each $x\in\mathcal X$, let
  $A^x={(A_a^x)}_{a\in\mathcal A}$ be a PVM on $\mathcal H$ and let $\Phi$ be as in~\eqref{eq:def-phi}.
Let  \begin{equation*}
    \varepsilon_{\inv}=\E_x\sum_a\langle A_a^x,(\Id-\Phi)A_a^x\rangle_\tau,
    \qquad \varepsilon_{\idem}=\norm{\Phi^2-\Phi}_{\infty\to\tau}.
  \end{equation*}
  There is a POVM ${(H_f)}_{f:\mathcal X\to\mathcal A}$ such that
  \begin{equation}
    1-\E_x\sum_f\tau(H_f A_{f(x)}^x)
    \leq C\bigl(\varepsilon_{\inv}+\varepsilon_{\idem}^{1/7}\bigr),
    \label{eq:assignment-rounding}
  \end{equation}
  where $C$ is an absolute constant.
\end{theorem}

The proof of the theorem is decomposed into two lemmas, each making use of one of the two error quantities. 
The first lemma uses the near-idempotence condition to exhibit a decomposition of the identity operator as a weighted sum of projections, such that each projection has small energy and satisfies an approximate local spectral gap condition. The lemma is a non-commutative analogue of the expander decomposition of Kun~\cite{kunSoficApproximations2019}, and we elaborate on this analogy in Section~\ref{sec:expander-dec} below. 

\begin{lemma}[Near-idempotent decomposition]
\label{lem:near-idempotent-decomposition}
There is an absolute constant $C$ such that the following holds. 
Let $\Phi$ be a mixed-unitary channel on a
finite-dimensional Hilbert space $\mathcal H$, and let
\[
  \varepsilon_{\idem}
  =\|\Phi^2-\Phi\|_{\infty\to\tau}.
\]
For every $0<\eta\le1$, there exist nonzero projections
$\Lambda_1,\ldots,\Lambda_N$ and positive weights
$w_1,\ldots,w_N$ such that
\[
  \sum_{i=1}^N w_i\Lambda_i\le I
\]
and the following properties hold.

\emph{(i) Coverage and boundary energy.}
\begin{equation}
\label{eq:decomposition-energy}
  \tau\left(I-\sum_iw_i\Lambda_i\right)
  +\sum_iw_i\mathcal E(\Lambda_i)
  \le C\left(\eta+
       \frac{\varepsilon_{\idem}}{\eta^6}\right).
\end{equation}

\emph{(ii) Approximate local spectral gap.}
For every family of Hermitian contractions
$Z_i=\Lambda_iZ_i\Lambda_i$,
\begin{equation}
\label{eq:decomposition-gap}
  \sum_iw_i
  \left\|
    Z_i-\frac{\tau(Z_i)}{\tau(\Lambda_i)}\Lambda_i
  \right\|_\tau^2
  \le
  C\left(
    \sum_iw_i\mathcal E(Z_i)
    +\eta+\frac{\varepsilon_{\idem}}{\eta^6}
  \right).
\end{equation}
\end{lemma}

The lemma has a simple proof when $\Phi$ is exactly idempotent. In that case the weights are not needed and the projections $\Lambda_i$ can be chosen to be mutually
orthogonal minimal projections of the fixed-point algebra of $\Phi$. We include the argument in Appendix~\ref{app:exact-decomposition}, as it can help to build intuition. For a nearly idempotent channel,
our construction follows the approach
of Alekseev, Liu, and Thom~\cite{alekseevSpectralGapInternality2026}.\footnote{Wang and Zhi~\cite{wangzhi2026ExplicitConnes} also construct
projections under a near-idempotence hypothesis. Applying their construction
directly here gives an error depending on the number of questions.}

The second lemma uses the bound on the energy of the point measurements and
the two estimates on the weighted projections.

\begin{lemma}[Assignment rounding]
\label{lem:assignment-extraction}
Under the same assumptions as Theorem~\ref{thm:assignment-rounding}, suppose there are nonzero projections
$\Lambda_1,\ldots,\Lambda_N$ and positive weights
$w_1,\ldots,w_N$ such that
\[
  \sum_i w_i\Lambda_i\le I
\]
and, for some $\beta\ge0$,
\begin{equation}
\label{eq:extraction-decomposition}
  \tau\left(I-\sum_iw_i\Lambda_i\right)
  +\sum_iw_i\mathcal E(\Lambda_i)\le\beta.
\end{equation}
Assume moreover that, for every family of Hermitian
contractions $Z_i=\Lambda_iZ_i\Lambda_i$,
\begin{equation}
\label{eq:extraction-gap}
  \sum_iw_i
  \left\|
    Z_i-\frac{\tau(Z_i)}{\tau(\Lambda_i)}\Lambda_i
  \right\|_\tau^2
  \le C_{\mathrm{gap}}
  \left(\sum_iw_i\mathcal E(Z_i)+\beta\right),
\end{equation}
where $C_{\mathrm{gap}}$ is an absolute constant.

Then there is a POVM $(H_f)_{f:\mathcal X\to\mathcal A}$
satisfying
\[
  1-\E_x\sum_f\tau(H_fA_{f(x)}^x)
  \le C\bigl(\varepsilon_{\inv}+\beta\bigr),
\]
where $C$ depends only on $C_{\mathrm{gap}}$.
\end{lemma}

We prove this lemma in \cref{sec:assignment-extraction}. The function
assigned to $\Lambda_i$ chooses an answer maximizing $\tau(\Lambda_i A_a^x)$
at each $x$. The effects $H_f$ are obtained by adding the weighted projections
with the same label and assigning the residual effect to any one function.

Theorem~\ref{thm:assignment-rounding} follows from the two lemmas in a straightforward manner.

\begin{proof}[Proof of Theorem~\ref{thm:assignment-rounding}]
First, observe that $\T$ is a self-adjoint, positive
contraction on $L_2(\tau)$, being an average of pinching
maps. Hence $\Phi=\T^k$ satisfies
$0\le\Phi\le\Id$. Moreover, $\Phi$ is a mixed-unitary channel as follows. 
For each $x\in\mathcal X$, let $(\xi_a)_{a\in\mathcal A}$ be
independent uniform signs and set
\[
  U_{x,\xi}=\sum_a\xi_a A_a^x.
\]
Then $U_{x,\xi}$ is a self-adjoint unitary and
\[
  \T(Z)=\E_{x,\xi}U_{x,\xi}ZU_{x,\xi}^*.
\]
Since compositions of mixed-unitary channels are
mixed-unitary, the same holds for $\Phi$.

Fix $0<\eta\le1$. By
Lemma~\ref{lem:near-idempotent-decomposition},
there are weighted projections $(w_i,\Lambda_i)_i$
satisfying the hypotheses of
Lemma~\ref{lem:assignment-extraction}, with
\[
  \beta\le C_0\left(
    \eta+\frac{\varepsilon_{\idem}}{\eta^6}
  \right).
\]
Applying the latter lemma to the point measurements
$(A_a^x)_{x,a}$ yields a function-valued POVM
$H=(H_f)_f$ satisfying
\[
\begin{aligned}
  \varepsilon_{\tr}(H)
  &\le C_1(\varepsilon_{\inv}+\beta)\\
  &\le C\left(
      \varepsilon_{\inv}+\eta+
      \frac{\varepsilon_{\idem}}{\eta^6}
    \right).
\end{aligned}
\]

Choose
$\eta=\varepsilon_{\idem}^{1/7}$ to obtain
\[
  \varepsilon_{\tr}(H)
  \le C\left(
    \varepsilon_{\inv}
    +\varepsilon_{\idem}^{1/7}
  \right).
\]
\end{proof}

\subsection{The graph case}
\label{sec:expander-dec}

To illuminate the technical lemmas introduced in the previous section, we include here analogues of the theorem and lemmas in the previous section, for the case where the mixed-unitary channel $\Phi$ corresponds to a random walk on a finite graph, i.e.\ each of the unitaries is a permutation matrix. The results in this section are not new and are not needed for our proof, but we include them for intuition. 

To make the correspondence explicit, restrict a permutation-matrix channel
to diagonal matrices, identified with functions on the vertex set. The channel acts as a random-walk operator. A diagonal projection is the
indicator of a set, and normalized trace is the uniform measure. So a diagonal point measurement is a labeling $a_x:V\to\mathcal A$ for each
question $x$.

We first state an analogue of Lemma~\ref{lem:near-idempotent-decomposition}. The proof follows from Kun's expander decomposition theorem~\cite[Theorem 3]{kunSoficApproximations2019}. The theorem describes that for a graph with a near-idempotent random walk operator, it can be decomposed into a group of disjoint expander subgraphs, with a small fraction of edges between the subgraphs. 

\begin{lemma}[Classical near-idempotent decomposition]
\label{lem:classical-decomposition}
 Let $(G_n)$ be a sequence
of finite $d$-regular undirected graphs for some fixed $d$, with vertex
sets $V_n$. Let $\mu_n$ be the uniform distribution
on $V_n$,
and the corresponding random-walk operator be $P_n$. Define the
Dirichlet energy by
\[
  \mathcal E_n(f)
  =\frac12\langle f,(\Id-P_n)f\rangle_{\mu_n}.
\]
Suppose that
\[
  \varepsilon_n
  :=\|P_n^2-P_n\|_{\infty\to L_2(\mu_n)}
  \longrightarrow 0.
\]
Then there exist a constant $C_{\mathrm P}>0$,
independent of $n$, and partitions
\[
  V_n=\bigsqcup_{i=1}^{N_n}S_{n,i}
\]
such that
\begin{equation}
\label{eq:classical-boundary}
  \sum_{i=1}^{N_n}
  \mathcal E_n(\mathbf 1_{S_{n,i}})=o(1),
\end{equation}
and, for every family of functions
$f_i:V_n\to[-1,1]$ supported on $S_{n,i}$,
\begin{equation}
\label{eq:classical-poincare}
  \sum_{i=1}^{N_n}
  \left\|
    f_i-
    \frac{\E_{\mu_n}f_i}{\mu_n(S_{n,i})}
    \mathbf 1_{S_{n,i}}
  \right\|_{L_2(\mu_n)}^2
  \le
  C_{\mathrm P}
  \sum_{i=1}^{N_n}\mathcal E_n(f_i)+o(1).
\end{equation}
The error terms $o(1)$ are independent of the
choice of the functions $f_i$, and
$C_{\mathrm P}$ only depends on $d$.
\end{lemma}
\begin{proof}[Proof sketch]
  For simplicity, we will drop the subscript $n$ in the proof.
  Since $P$ is an $L_2(\mu)$ contraction, factoring
  $P^4-P^2=P(P+\Id)(P^2-P)$ gives
  \begin{equation*}
    \norm{(P^4-P^2)f}_{L_2(\mu)}
    \leq2\varepsilon\norm{f}_\infty
  \end{equation*}
  for every real-valued function $f$ on $V$.
  In particular, fixing any constant $c\in(0,1)$ (say $c=1/2$), we obtain
  \begin{equation*}
    \norm{(P^4-P^2)f}_{L_2(\mu)}
    \leq c\norm{(P^2-\Id)f}_{L_2(\mu)}+2\varepsilon\norm{f}_\infty.
  \end{equation*}
  In condition~(1) of~\cite[Theorem~3]{kunSoficApproximations2019}, the author used
  the unnormalized $\ell_2(V)$ norm.
  Multiplying both sides by $\abs{V}^{1/2}$ verifies condition~(1).
  By condition~(4) of that theorem, there exist $d$-regular graphs $G'$ on
  $V$ whose connected components all have Cheeger constant at least some
  $\gamma>0$ depending only on $d$, such that the fraction of changed edges
  satisfies $\delta:=\abs{E(G)\mathbin{\triangle}E(G')}/\abs{V}\to0$.

  Let $S_i$ be the connected components of $G'$, and let $\En'$
  denote the Dirichlet energy of $G'$.
  For any $d$-regular undirected graph $H$ on $V$, the Dirichlet energy
  satisfies
  \begin{equation*}
    \En_H(f)
    =\frac{1}{2d\abs{V}}
      \sum_{\{u,v\}\in E(H)}{(f(u)-f(v))}^2.
  \end{equation*}
  Since in $G'$, any two distinct components $S_i$ and $S_j$ are disconnected,
  every edge of $G$ joining them lies in $E(G)\mathbin{\triangle}E(G')$.
  Each such edge contributes $1$ to the edge sum of $\En(\one_{S_i})$
  for exactly two indices $i$, which yields
  \begin{equation*}
    \sum_i\En(\one_{S_i})
    \leq\frac{2\abs{E(G)\mathbin{\triangle}E(G')}}{2d\abs{V}}
    =\frac{\delta}{d}
    =o(1),
  \end{equation*}
  proving~\cref{eq:classical-boundary}.

  Finally, on each component $S_i$ of $G'$, Cheeger's inequality gives a constant
  $C_{\mathrm{P}}>0$, depending only on $d$ and $\gamma$, such that
  \begin{equation*}
    \norm*{
      f_i-\frac{\E_\mu f_i}{\mu(S_i)}\one_{S_i}
    }_{L_2(\mu)}^2
    \leq C_{\mathrm{P}}\En'(f_i)
  \end{equation*}
  for every $i$.
  To replace $\En'$ by $\En$, note that the functions $f_i$ have disjoint
  supports and satisfy $\abs{f_i}\leq1$, so every edge $\{u,v\}$ has
  $\sum_i{(f_i(u)-f_i(v))}^2\leq4$.
  Since at most $\delta\abs{V}$ edges belong to $E(G')\setminus E(G)$,
  summing over $i$ gives
  \begin{equation*}
    \sum_i\En'(f_i)
    \leq\sum_i\En(f_i)+\frac{4\delta\abs{V}}{2d\abs{V}}
    =\sum_i\En(f_i)+\frac{2\delta}{d}.
  \end{equation*}
  Summing the Cheeger bound over $i$ and substituting this estimate gives
  \cref{eq:classical-poincare} with an additive error
  $2C_{\mathrm{P}}\delta/d=o(1)$ independent of the functions $f_i$.
\end{proof}

In the lemma the indicators $\one_{S_i}$
play the role of the projections $\Lambda_i$ in
Lemma~\ref{lem:near-idempotent-decomposition}. Here, all weights can be taken equal to one.
\Cref{eq:classical-poincare} can be viewed as an average local Poincar\'e inequality 
over each component $S_i$, with a uniform constant $C_{\mathrm P}$ independent of $n$. 

The analogue of Lemma~\ref{lem:assignment-extraction} assigns a single function
$f_i:\mathcal X\to\mathcal A$ to each component $S_i$.
For each question, it chooses the most frequent answer on that component.
The local Poincaré inequality bounds the fraction of answers changed by
this choice, as shown in the following lemma.

\begin{lemma}[Assignment rounding on a graph]%
  \label[lemma]{lem:graph-assignment-rounding}% chktex 10
  Let $G$ be a finite regular undirected graph with vertex set $V$, uniform
  measure $\mu$, random-walk operator $P$, and energy
  $\En(g)=\tfrac12\langle g,(\Id-P)g\rangle_\mu$.
  Let $V=\bigsqcup_i S_i$ be a partition into nonempty sets.
  Suppose that, for some $\beta\geq0$ and $C_{\mathrm P}>0$,
  \begin{equation*}
    \sum_i\En(\one_{S_i})\leq\beta
  \end{equation*}
  and every family $g_i:V\to[-1,1]$ supported on $S_i$ satisfies
  \begin{equation}
    \sum_i\norm*{g_i-\frac{\E_\mu g_i}{\mu(S_i)}\one_{S_i}}_{L_2(\mu)}^2
    \leq C_{\mathrm P}\left(\sum_i\En(g_i)+\beta\right).
    \label{eq:graph-rounding-gap}
  \end{equation}
  Let $\mathcal X,\mathcal A$ be finite sets, let $\nu$ be a distribution
  on $\mathcal X$, and let $a_x:V\to\mathcal A$ be a labeling for each question $x$.
  For a uniform vertex $v$ and a uniform neighbor $w$ of $v$ on $G$, set
  \begin{equation*}
    \varepsilon_{\inv}
    =\Pr_{x\sim\nu,v,w}[a_x(v)\ne a_x(w)]
    =2\E_{x\sim\nu}\sum_a\En(\one_{\{a_x=a\}}).
  \end{equation*}
  Then there are functions $f_i:\mathcal X\to\mathcal A$ such that
  \begin{equation}
    \E_{x\sim\nu}\sum_i
    \mu\bigl(\{v\in S_i:a_x(v)\ne f_i(x)\}\bigr)
    \leq C(\varepsilon_{\inv}+\beta),
    \label{eq:graph-assignment-rounding}
  \end{equation}
  where $C$ depends only on $C_{\mathrm P}$.
\end{lemma}

\begin{proof}
  Fix $x$, let $p_{i,a}=\Pr_{v\sim\mu}[a_x(v)=a\mid v\in S_i]$, and set 
  $f_i(x)=
  \arg\max_a p_{i,a}$.
  The error on question $x$ is bounded by
  \begin{equation*}
    \sum_i\mu(S_i)(1-\max_a p_{i,a})
    \leq\sum_i\mu(S_i)\left(1-\sum_a p_{i,a}^2\right).
  \end{equation*}
  To bound the right-hand side, let $\xi=(\xi_a)_{a\in\mathcal A}$ be
  independent uniform signs in $\{-1,1\}$, and apply
  \cref{eq:graph-rounding-gap} to
  $g_i(v)=\one_{S_i}(v)\xi_{a_x(v)}=\sum_a\xi_a\one_{S_i\cap\{a_x=a\}}(v)$.
  Note that $\norm{g_i}_{L_2(\mu)}^2=\mu(S_i)$ and
  $\E_\mu g_i=\mu(S_i)\sum_a\xi_a p_{i,a}$.
  Taking expectations over $\xi$ on
  the left-hand side of \cref{eq:graph-rounding-gap} gives, for each $i$,
  \begin{align*}
    \E_\xi\norm*{g_i-\frac{\E_\mu g_i}{\mu(S_i)}\one_{S_i}}_{L_2(\mu)}^2
    &=\E_\xi\left[
      \norm{g_i}_{L_2(\mu)}^2-\frac{(\E_\mu g_i)^2}{\mu(S_i)}
    \right] \\
    &=\mu(S_i)\left(1-\sum_a p_{i,a}^2\right).
  \end{align*}
  On the right-hand side, expanding
  $\En(g_i)=\tfrac12\langle g_i,(\Id-P)g_i\rangle_\mu$ and taking expectations over $\xi$ gives
  \begin{align*}
    \E_\xi[\En(g_i)]
    &=\frac12\sum_{a,b}\E_\xi[\xi_a\xi_b]
      \langle\one_{S_i\cap\{a_x=a\}},(\Id-P)\one_{S_i\cap\{a_x=b\}}\rangle_\mu \\
    &=\sum_a\En(\one_{S_i\cap\{a_x=a\}}).
  \end{align*}
  Averaging \cref{eq:graph-rounding-gap} over $\xi$ therefore gives
  \begin{equation*}
    \sum_i\mu(S_i)\left(1-\sum_a p_{i,a}^2\right)
    \leq C_{\mathrm P}\left(
      \sum_{i,a}\En(\one_{S_i\cap\{a_x=a\}})+\beta
    \right).
  \end{equation*}
  For any partition over $V$, the sum of the energies of its indicators is the half of the probability that a uniform edge crosses the partition. Since for our refined partition
   $V=\bigsqcup_{i,a}(S_{i}\cap\{a_x=a\})$, the crossing edge will be contributed in at least one of the two partitions, we have
  \begin{equation*}
    \sum_{i,a}\En(\one_{S_i\cap\{a_x=a\}})
    \leq\sum_i\En(\one_{S_i})+\sum_a\En(\one_{\{a_x=a\}}).
  \end{equation*}
  Averaging over $x$ gives an error at most
  $C_{\mathrm P}(\varepsilon_{\inv}/2+2\beta)$.
\end{proof}

Grouping pieces with the same assignment gives indicator functions
$H_f=\sum_{i:f_i=f}\one_{S_i}$ with $\sum_f H_f=1$.
The left-hand side of \cref{eq:graph-assignment-rounding} is exactly
$1-\E_x\sum_f\E_\mu[H_f\one_{\{a_x=f(x)\}}]$, matching the conclusion of
Lemma~\ref{lem:assignment-extraction}.

Combining the two steps gives the following asymptotic counterpart of
\cref{thm:assignment-rounding}.

\begin{corollary}[Graph assignment theorem]%
  \label[corollary]{cor:graph-assignment-theorem}% chktex 10
  Given a family of finite $d$-regular undirected graphs $(G_n)$ with vertex sets $V_n$, let $\mu_n$ be the uniform distribution on $V_n$, and let $P_n$ be the corresponding random-walk operator. 
  Suppose that
\[
  \varepsilon_n
  :=\|P_n^2-P_n\|_{\infty\to L_2(\mu_n)}
  \longrightarrow 0,
\]
  there are partitions $V_n=\bigsqcup_i S_{n,i}$ such that the following holds.
  For any finite sets $\mathcal X_n,\mathcal A_n$, any distribution $\nu_n$
  on $\mathcal X_n$, and any labelings $a_{n,x}:V_n\to\mathcal A_n$, there is
  a map $F_n:V_n\to\mathcal A_n^{\mathcal X_n}$ constant on each $S_{n,i}$ with
  \begin{equation*}
    \Pr_{x\sim\nu_n,v\sim\mu_n}[F_n(v)(x)\ne a_{n,x}(v)]
    \leq C\varepsilon_{\inv,n}+o(1),
  \end{equation*}
  where $\varepsilon_{\inv,n}=\Pr_{x\sim\nu_n,v,w}[a_{n,x}(v)\ne a_{n,x}(w)]$
  for a uniform vertex $v$ and a uniform neighbor $w$ of $v$.
  Moreover, for the same distribution of $(v,w)$,
  \begin{equation*}
    \Pr_{v,w}[F_n(v)\ne F_n(w)]=o(1).
  \end{equation*}
  The constant $C$ depends only on $d$.
\end{corollary}

\subsection{Proof of Lemma~\ref{lem:near-idempotent-decomposition}}

The proof of Lemma~\ref{lem:near-idempotent-decomposition} proceeds in two steps. In the first step we introduce an algorithm that selects a family of (possibly overlapping) projections of small energy, together with a small exceptional subspace. The projections are chosen to have minimal rank among projections that have sufficiently small energy, and sufficiently small overlap with previously chosen projections. This minimum rank condition will be subsequently used to obtain the local spectral gap condition in the lemma. In the second step, the overlapping projections are reorganized into the weighted projections promised by the lemma, in such a way that the needed conditions are not too much affected. 

\subsubsection{Improving projections}

We start with some preliminary lemmas that will be used subsequently. The first shows that for any near-idempotent mixed-unitary channel $\Phi$, applying $\Phi$ to a collection of mutually orthogonal projections leads to positive operators that have small energy. 

\begin{proposition}%
  \label[proposition]{prop:orthogonal-sum}% chktex 10
  Let $\Phi$ be mixed-unitary and put
  $\varepsilon_{\idem}=\norm{\Phi^2-\Phi}_{\infty\to\tau}$.
  For any mutually orthogonal projections ${(P_j)}_j$,
  \begin{equation}
    \sum_j\En(\Phi(P_j))\leq\tfrac12\varepsilon_{\idem}.
    \label{eq:orthogonal-smoothed-energy}
  \end{equation}
\end{proposition}
\begin{proof}
  Take independent uniform signs $\xi_j$ and set $Z=\sum_j\xi_j P_j$.
  Orthogonality gives $\norm{Z}_{\op}\leq1$. By linearity of $\Phi$, averaging over the signs
  eliminates the cross terms, so
  \begin{equation*}
    2\sum_j\En(\Phi(P_j))
    =\E_\xi\langle\Phi(Z),(\Phi-\Phi^2)(Z)\rangle_\tau
    \leq\varepsilon_{\idem},
  \end{equation*}
  where the inequality uses $\norm{\Phi(Z)}_\tau\leq1$.
\end{proof}

The previous proposition provides us a set of positive operators with small energy, but they are not necessarily projections. The next lemma shows that thresholding $\Phi(P)$ gives a projection whose energy is small
whenever $\En(\Phi(P))$ is small relative to $\tau(P)$. The lemma is a variant of the projection improvement argument of Alekseev, Liu, and
Thom~\cite[Theorem~2.4]{alekseevSpectralGapInternality2026}.

\begin{lemma}[Projection improvement]%
  \label[lemma]{lem:projection-improvement}% chktex 10
  Let $\eta\geq0$ and let $P$ be a nonzero projection such that
  $\En(\Phi(P))\leq\eta\tau(P)$.
  There is an $s\in(1/2,2/3)$ such that $\Pi=\one_{[s,1]}(\Phi(P))$ satisfies
  \begin{equation}
    \rank\Pi<2\rank P,\qquad \En(\Pi)\leq6\sqrt{\eta}\,\tau(P),\qquad
    \norm{\Pi-P}_\tau^2\leq10\En(P).
    \label{eq:projection-improvement}
  \end{equation}
\end{lemma}
\begin{proof}
  Let $B=\Phi(P)$, so $0\leq B\leq I$ and $\tau(B)=\tau(P)$.
  Applying \cref{lem:spectral-cuts} to $B$ and restricting the integral to
  $(1/2,2/3)$ gives
  \begin{equation*}
    \int_{1/2}^{2/3}2t\,\En\bigl(\one_{[t,1]}(B)\bigr)\,dt
    \leq\norm{B}_\tau\sqrt{\En(B)}.
  \end{equation*}
  Since $\int_{1/2}^{2/3}2t\,dt={(2/3)}^2-{(1/2)}^2=7/36>1/6$, there is an
  $s\in(1/2,2/3)$ such that $\Pi=\one_{[s,1]}(B)$ satisfies
  \begin{equation*}
    \En(\Pi)\leq6\norm{B}_\tau\sqrt{\En(B)}\leq6\sqrt{\eta}\,\tau(P),
  \end{equation*}
  since $\tau(B^2)\leq\tau(B)=\tau(P)$.
  The rank bound follows from $s\Pi\leq B$ and $s>1/2$.

  For the distance bound, the same cutoff gives $I-\Pi\leq3(I-B)$ and
  $\Pi\leq2B$.
  Both $\tau(P(I-B))$ and $\tau((I-P)B)$ equal $2\En(P)$, since
  $\tau(B)=\tau(P)$.
  Note that 
  \begin{align*}
    \tau((I-P)B)=\tau(P(I-B))=\tau(P(P-B))=2\En(P),
  \end{align*}
  where the first equality uses $\tau(B)=\tau(P)$ and the second uses $P^2=P$.
  Hence
  \begin{align*}
    \norm{\Pi-P}_\tau^2
    &=\tau(P(I-\Pi))+\tau((I-P)\Pi)\\
    &\leq3\tau(P(I-B))+2\tau((I-P)B)=10\En(P).
    \qedhere
  \end{align*}
\end{proof}

\subsubsection{Projection selection}\label{sec:projection-selection}

The heart of the proof of Lemma~\ref{lem:near-idempotent-decomposition} is the following procedure for generating a family of (possibly overlapping) projections. 
Fix a mixed-unitary channel $\Phi$ and $0<\eta\leq1$. Let $\theta=\eta^6$ and $\kappa=2^{-12}$.
Call a nonzero projection $P$ exceptional if
$\En(\Phi(P))>\theta\tau(P)$. 

We first perform a pre-processing step. We choose a maximal family of mutually orthogonal exceptional projections
$E_1,\ldots,E_m$ and set $Q=I-\sum_j E_j$.

Next, proceed iteratively as follows. Let $S_0=0$. At each step $i$,
we set $\Delta_i=I-{(I+S_{i-1})}^{-1}$, and choose a nonzero
projection $P_i\leq Q$ of minimum rank satisfying
\begin{equation}
  \En(P_i)+\norm{\Delta_i P_i}_\tau^2<\kappa\tau(P_i).
  \label{eq:projection-selection-rule}
\end{equation}
If no such projection exists, set $n=i$, $\Pi_n=I$, and stop.
Otherwise, apply \cref{lem:projection-improvement} to $P_i$ with parameter
$\eta^6$ to obtain $\Pi_i$, and continue with $S_i=S_{i-1}+\Pi_i$.

The next lemma shows that this process terminates with a collection of projections that is not too large, has small energy, and satisfies an additional condition~\eqref{eq:selection-certificate} which will be used later on to obtain the local spectral gap condition.

\begin{lemma}[Projection selection]%
  \label[lemma]{lem:projection-selection}% chktex 10
  The selection process produces a projection $Q$ and a finite family of
  nonzero projections $\Pi_1,\ldots,\Pi_n$ with $\Pi_n=I$.
  With $\varepsilon_{\idem}=\norm{\Phi^2-\Phi}_{\infty\to\tau}$, we have
  \begin{equation}
    \tau(I-Q)\leq\frac{\varepsilon_{\idem}}{2\eta^6},\qquad
    \sum_i\tau(\Pi_i)\leq17,\qquad \sum_i\En(\Pi_i)\leq48\eta^3.
    \label{eq:selected-projection-bounds}
  \end{equation}
  For each $i$, every projection $Y\leq Q$ with $\rank Y\leq\rank\Pi_i/2$
  satisfies
  \begin{equation}
    \En(Y)+\norm{\Delta_i Y}_\tau^2\geq\kappa\tau(Y).
    \label{eq:selection-certificate}
  \end{equation}
\end{lemma}
\begin{proof}
  The bound on $\tau(I-Q)$ follows from \cref{eq:orthogonal-smoothed-energy}:
\begin{equation}
  \theta\tau(I-Q)\leq\sum_j\En(\Phi(E_j))\leq\tfrac12\varepsilon_{\idem}.
  \label{eq:exceptional-mass}
\end{equation}
  Each chosen $P_i$ lies in $Q$, so $\En(\Phi(P_i))\leq\eta^6\tau(P_i)$.
  From \cref{lem:projection-improvement}, we know that $\rank\Pi_i<2\rank P_i$ and
  $\En(\Pi_i)\leq6\eta^3\tau(P_i)$.
  Every projection $Y\leq Q$ with $\rank Y\leq\rank\Pi_i/2$ also has smaller
  rank than $P_i$ and satisfies \cref{eq:selection-certificate},
  since $P_i$ is the minimal projection selected.

  To bound the total trace, set $R_i={(I+S_i)}^{-1}$, so
  $R_{i-1}=I-\Delta_i$ and $\norm{R_{i-1}}_{\op}\leq1$.
  \Cref{eq:projection-selection-rule,lem:projection-improvement} give
  $\norm{\Delta_i P_i}_\tau<\sqrt{\kappa}\norm{P_i}_\tau$ and
  $\norm{\Pi_i-P_i}_\tau\leq\sqrt{10\En(P_i)}<\sqrt{10\kappa}\norm{P_i}_\tau$.
  With $\kappa=2^{-12}$, we obtain
  \begin{align*}
    \norm{R_{i-1}\Pi_i}_\tau
    &=\norm{(I-\Delta_i P_i)+R_{i-1}(\Pi_i-P_i)}_\tau\\
    &\geq\norm{P_i}_\tau-\norm{\Delta_i P_i}_\tau
      -\norm{R_{i-1}(\Pi_i-P_i)}_\tau\\
    &\geq\norm{P_i}_\tau-\norm{\Delta_i P_i}_\tau-\norm{\Pi_i-P_i}_\tau\\
    &\geq\bigl(1-\sqrt{\kappa}-\sqrt{10\kappa}\bigr)\norm{P_i}_\tau\\
    &\geq\tfrac12\norm{P_i}_\tau.
  \end{align*}
  The inverse identity and $R_{i-1}\leq I$ give
  \begin{equation*}
    R_{i-1}-R_i
    =R_{i-1}\Pi_i{(I+\Pi_i R_{i-1}\Pi_i)}^{-1}\Pi_i R_{i-1}
    \geq\tfrac12 R_{i-1}\Pi_i R_{i-1}.
  \end{equation*}
  Taking trace on both sides gives $\tau(R_{i-1}-R_i)\geq\tau(P_i)/8$. Since $R_0=I$ and
  $R_i\geq0$, every partial sum of $\tau(P_i)$ is at most eight.
  Each $P_i$ has rank at least one, so selection stops after finitely many steps.
  \Cref{lem:projection-improvement} provides 
  \begin{align*}
     \sum_{i<n}\tau(\Pi_i)\leq16,\qquad \sum_{i<n}\En(\Pi_i)\leq48\eta^3.
  \end{align*}

  At $i=n$, the stopping rule gives \cref{eq:selection-certificate} for every
  projection in $Q$.
  Appending $I$ adds one to the total trace and zero to the energy.
\end{proof}

\subsubsection{Converting selected projections to weighted projections}%
\label{sec:projection-conversion}

The selected projections $\Pi_i$ from the previous section can overlap with each other.
In this section, we start from constructing effects $M_i$ whose sum nearly covers the identity, 
then decompose each effect into weighted spectral projections.

The first idea to construct the effects $M_i$ is to apply
Gram--Schmidt orthogonalization to the selected projections $\Pi_i$. % chktex 8
Consider the ordered block row $\Pi=[\Pi_1\ \cdots\ \Pi_n]$ and apply
ordinary Gram--Schmidt to its columns. % chktex 8
Let $V_i$ be the span of the first $i$ blocks and $V_0=\{0\}$.
After Gram--Schmidt, block $i$ contributes the orthogonal % chktex 8
projection onto $V_i\ominus V_{i-1}$.
These projections are mutually orthogonal and sum to $I$ when $\Pi_n=I$.

However, the Gram--Schmidt process is not stable under small perturbations. When two columns are nearly parallel, the process can produce large errors. 
% For example, take two rank-one projections onto the lines
% spanned by $e_1$ and $e_1+t e_2$ in $\C^2$, respectively.
% For every $t\ne0$, the second block contributes the projection onto $e_2$.
% At $t=0$ it contributes zero, even though the input projections vary
% continuously.
To stabilize this construction, we place $\sqrt{\eta}\,I$ below $\Pi$ before
orthogonalizing the columns. We then take the QR factorization
\begin{equation*}
  \begin{pmatrix} \Pi \\ \sqrt{\eta}\,I \end{pmatrix}
  =Q_\Pi R_\Pi,\qquad Q_\Pi=\begin{pmatrix} X_\Pi \\ Y_\Pi \end{pmatrix}.
\end{equation*}
Here $X_\Pi=[X_{\Pi,1}\ \cdots\ X_{\Pi,n}]$ consists of the first
$\dim\mathcal H$ rows of $Q_\Pi$. Define $M_i(\Pi)=X_{\Pi,i}X_{\Pi,i}^*$, so
$\sqrt{M_i(\Pi)}=|X_{\Pi,i}^*|$, and write $M_i=M_i(\Pi)$ when $\Pi$ is fixed.

After the first $i$ blocks, let $S_i=\sum_{j\leq i}\Pi_j$ and
$D_i=I-\sum_{j\leq i}M_j$, with $S_0=0$ and $D_0=I$.
We have the following claim about the QR decomposition for any
ordered family of projections $\Pi_1,\ldots,\Pi_n$.

\begin{claim}\label{claim:410}
  $D_i$ satisfies
  \begin{equation}
    (\eta I+S_i)D_i=\eta I.
    \label{eq:qr-uncovered}
  \end{equation}
  In other words, $M_i=D_{i-1}-D_i=\eta I((\eta I+S_{i-1})^{-1}- (\eta I+S_i)^{-1})$.
\end{claim}

\begin{proof}
  Let $C$ and $X$ consist of the first $i$ blocks of $\Pi$ and $X_\Pi$,
  respectively, and let $R$ be the corresponding leading block of $R_\Pi$.
  Then $CC^*=S_i$ and $D_i=I-XX^*$, with $0\leq D_i\leq I$ since $\norm{X}\leq 1$.
  By triangularity, $XR=C$ and $R^*R=\eta I+C^*C$, so
  \begin{equation*}
    (\eta I+S_i)XR=(\eta I+CC^*)C=CR^*R.
  \end{equation*}
  Cancel $R$ and multiply on the right by $X^*$ to get
  $(\eta I+S_i)XX^*=CC^*=S_i$, proving \cref{eq:qr-uncovered}.
  Thus $S_i$ determines $D_i$ uniquely, and the two commute.
\end{proof}

The following lemma accomplishes the first step of the transformation of the $\Pi_i$.

\begin{lemma}[Effects from the selected projections]%
  \label[lemma]{lem:resolvent-effects}% chktex 10
  There are effects $M_1,\ldots,M_n$ such that
  \begin{equation*}
    0\leq I-\sum_i M_i\leq\eta I,\qquad \rank M_i\leq\rank\Pi_i.
  \end{equation*}
  Their overlap and energy satisfy
  \begin{equation*}
    \tau(\Delta_i^2 M_i)\leq\eta\tau(\Pi_i),\qquad
    \sum_i\En(\sqrt{M_i})\leq4\eta^{-1}\sum_i\En(\Pi_i).
  \end{equation*}
\end{lemma}

\begin{proof}
We show each of the four required properties in turn. 

For coverage, $\Pi_n=I$ gives $S_n\geq I$.
Since $D_n\geq0$ commutes with $S_n$, \cref{eq:qr-uncovered} gives
$(1+\eta)D_n\leq(\eta I+S_n)D_n=\eta I$.

  For rank, from the fact that
  $M_i=D_{i-1}-D_i$, we obtain
  \begin{equation*}
    (\eta I+S_{i-1})M_i=\Pi_i D_i.
  \end{equation*}
  The factor $\eta I+S_{i-1}$ is invertible, so $\rank M_i\leq\rank\Pi_i$.

  For overlap, $M_i\leq D_{i-1}$ since $D_i\geq0$.
  As $\Delta_i$ is a function of $S_{i-1}$ and $\Delta_i^2\leq S_{i-1}$,
  \begin{equation*}
    \Delta_i M_i\Delta_i\leq\Delta_i^2 D_{i-1}
    \leq S_{i-1}D_{i-1}=\eta(I-D_{i-1})\leq\eta I.
  \end{equation*}
  Since $\Delta_i M_i\Delta_i$ has rank at most $\rank\Pi_i$, taking its
  normalized trace gives $\tau(\Delta_i^2 M_i)\leq\eta\tau(\Pi_i)$.

 To bound the energy property requires a bit more work.
  We use stability of the QR decomposition from~\cref{sec:matrix-factor-stability}.
  Draw $U$ from the representation $\Phi(Z)=\E_U UZU^*$, set
  $\widetilde\Pi_j=U\Pi_j U^*$ and
  $\widetilde\Pi=[\widetilde\Pi_1\ \cdots\ \widetilde\Pi_n]$, and construct
  $M_i(\widetilde\Pi)$ using the same $\eta$.
  This conjugates every $S_i$ by $U$, hence also every $D_i$ by uniqueness in
  \cref{eq:qr-uncovered}.
  Taking differences gives $M_i(\widetilde\Pi)=UM_i U^*$.

  Along the line segment joining the two lifted matrices, every point has the
  form
  \begin{equation*}
    \begin{pmatrix} (1-t)\Pi+t\widetilde\Pi \\ \sqrt{\eta}\,I \end{pmatrix},
    \qquad 0\leq t\leq1,
  \end{equation*}
  whose smallest singular value is at least $\sqrt{\eta}$.
  Applying~\cref{lem:AY-ineq} to
  each block and applying~\cref{lem:qr-stability} to the whole matrix gives
  \begin{equation}
    \sum_i\norm{\sqrt{M_i(\Pi)}-\sqrt{M_i(\widetilde\Pi)}}_F^2
    \leq2\norm{X_\Pi-X_{\widetilde\Pi}}_F^2
    \leq2\norm{Q_\Pi-Q_{\widetilde\Pi}}_F^2
    \leq\frac{4}{\eta}\sum_j\norm{\Pi_j-\widetilde\Pi_j}_F^2.
    \label{eq:lifted-stability}
  \end{equation}
  Divide \cref{eq:lifted-stability} by $4\dim\mathcal H$ and average over $U$.
  Since $\tfrac14\E_U\norm{Z-UZU^*}_\tau^2=\En(Z)$ by
  \cref{eq:dirichlet-energy}, this gives the energy bound.
\end{proof}

Now we decompose each effect $M_i$ into weighted projections $\Lambda_i$.
The following lemma decomposes a bounded-energy positive operator as a linear combination of spectral cut projections.

\begin{lemma}[Energy of spectral layers]%
  \label[lemma]{lem:effect-layers}% chktex 10
  For every effect $0\leq M\leq I$, there are spectral projections
  $\Lambda_j=\one_{[\lambda_j,1]}(M)$ and positive weights $w_j$ such that
  \begin{equation*}
    M=\sum_j w_j\Lambda_j,\qquad
    \sum_j w_j\En(\Lambda_j)\leq\sqrt{\tau(M)\En(\sqrt M)}.
  \end{equation*}
  Here $\lambda_j$ is the $j$th smallest eigenvalue of $M$.
\end{lemma}
To see why we use spectral cut projections  instead of the eigenstate projections themselves, consider $M=(1-\delta)I+\delta P$ for
a nontrivial projection $P$. Its eigenspace decomposition
is $\{P,(1-\delta)(I-P)\}$, with total energy $(2-\delta)\En(P)$.
Using $I$ and $P$ instead gives total energy $\delta\En(P)$.
\begin{proof}
  For $M=0$ take the empty family.
  Otherwise let $0<\lambda_1<\cdots<\lambda_h$ be the distinct positive
  eigenvalues of $M$ and set $\lambda_0=0$.
  Take $\Lambda_j=\one_{[\lambda_j,1]}(M)$ and $w_j=\lambda_j-\lambda_{j-1}$.
  On each eigenspace the weights telescope, giving $M=\sum_j w_j\Lambda_j$.
  For $t\in(\sqrt{\lambda_{j-1}},\sqrt{\lambda_j}]$, we have
  $\one_{[t,1]}(\sqrt M)=\one_{[t^2,1]}(M)=\Lambda_j$, while
  $\one_{[t,1]}(\sqrt M)=0$ for $t>\sqrt{\lambda_h}$.
  Applying \cref{lem:spectral-cuts} to $\sqrt M$ therefore yields
  \begin{align*}
    \sum_{j=1}^h w_j\En(\Lambda_j)
    &=\sum_{j=1}^h\left(\int_{\sqrt{\lambda_{j-1}}}^{\sqrt{\lambda_j}}
      2t\,dt\right)\En(\Lambda_j)\\
    &=\int_0^1 2t\,\En\bigl(\one_{[t,1]}(\sqrt M)\bigr)\,dt
    \leq\sqrt{\tau(M)\En(\sqrt M)}.
    \qedhere
  \end{align*}
\end{proof}

The following corollary combines the two preceding lemmas. 

\begin{corollary}[Conversion to weighted projections]%
  \label[corollary]{cor:projection-conversion}% chktex 10
  There are finite
  families of nonzero projections $\Lambda_{ij}$ and positive weights $w_{ij}$
  such that $\rank\Lambda_{ij}\leq\rank\Pi_i$ and
  \begin{equation}
    0\leq I-\sum_{i,j}w_{ij}\Lambda_{ij}\leq\eta I.
    \label{eq:conversion-coverage}
  \end{equation}
  The total boundary energy and the total overlap satisfy
  \begin{align}
    \sum_{i,j}w_{ij}\En(\Lambda_{ij})
    &\leq\sqrt{4\eta^{-1}\sum_i\En(\Pi_i)},
    \label{eq:conversion-energy}\\
    \sum_{i,j}w_{ij}\norm{\Delta_i\Lambda_{ij}}_\tau^2
    &\leq\eta\sum_i\tau(\Pi_i).
    \label{eq:conversion-overlap}
  \end{align}
\end{corollary}
\begin{proof}
  Apply \cref{lem:effect-layers} to each effect from
  \cref{lem:resolvent-effects}, writing $M_i=\sum_j w_{ij}\Lambda_{ij}$.
  Each layer has rank at most $\rank M_i\leq\rank\Pi_i$, and summing over
  $i$ gives \cref{eq:conversion-coverage}.
  For the energy bound, sum the estimate in \cref{lem:effect-layers} and
  apply Cauchy's inequality with $\sum_i\tau(M_i)\leq1$ to get
  \begin{equation*}
    \sum_{i,j}w_{ij}\En(\Lambda_{ij})
    \leq\sum_i\sqrt{\tau(M_i)\En(\sqrt{M_i})}
    \leq\sqrt{\sum_i\En(\sqrt{M_i})}
    \leq\sqrt{4\eta^{-1}\sum_i\En(\Pi_i)}.
  \end{equation*}
  For the overlap, take the trace of $M_i=\sum_j w_{ij}\Lambda_{ij}$ against
  $\Delta_i^2$ and apply \cref{lem:resolvent-effects} to get
  \begin{equation*}
    \sum_j w_{ij}\norm{\Delta_i\Lambda_{ij}}_\tau^2
    =\tau(\Delta_i^2 M_i)\leq\eta\tau(\Pi_i).
  \end{equation*}
  Summing over $i$ gives \cref{eq:conversion-overlap}.
\end{proof}

\subsubsection{Local expansion}

As the last step we use the minimum rank condition enforced in the selection algorithm to prove local expansion.
This is based on a form of Cheeger inequality that includes an additive error to compensate for the lack of expansion, as in
 Alekseev, Liu, and
Thom~\cite[Lemma~4.2]{alekseevSpectralGapInternality2026}.

\begin{lemma}[Local Poincaré inequality]%
  \label[lemma]{lem:local-scalarization}% chktex 10
  Let $\Lambda$ be a nonzero projection and fix $h>0$ and $\delta\geq0$.
  Suppose every projection $Y\leq\Lambda$ of rank at most $\rank\Lambda/2$
  satisfies $\En(Y)\geq h\tau(Y)-\delta$.
  Then every Hermitian contraction $Z=\Lambda Z\Lambda$ satisfies
  \begin{equation}
    \norm*{Z-\frac{\tau(Z)}{\tau(\Lambda)}\Lambda}_\tau^2
    \leq C_h\bigl(\En(Z)+\En(\Lambda)+\delta\bigr).
    \label{eq:local-scalarization}
  \end{equation}
\end{lemma}
\begin{proof}
  Choose a median $m\in[-1,1]$ of $Z$ on $\Lambda\mathcal H$, and decompose
  $Z-m\Lambda=Z_+-Z_-$ into its positive and negative parts, so
  $Z_+,Z_-\geq0$ and $Z_+Z_-=0$.
  Both $Z_+$ and $Z_-$ have support at most $\Lambda$, rank at most
  $\rank\Lambda/2$, and operator norm at most $2$.

  We first bound $\norm{Z_+}_\tau^2$.
  Since $0\leq Z_+^2/4\leq I$, applying \cref{lem:effect-layers} to $Z_+^2/4$
  and rescaling the weights by $4$ gives spectral cut projections
  $P_j$ of $Z_+$ and positive weights $w_j$ with $\sum_j w_j\leq4$ such
  that $Z_+^2=\sum_j w_j P_j$ and
  \begin{equation*}
    \sum_j w_j\En(P_j)
    \leq4\sqrt{\tau(Z_+^2/4)\,\En(Z_+/2)}
    =\norm{Z_+}_\tau\sqrt{\En(Z_+)}.
  \end{equation*}
  Each $P_j$ satisfies $P_j\leq\Lambda$ and $\rank P_j\leq\rank\Lambda/2$, so
  the condition $\En(P_j)\geq h\tau(P_j)-\delta$ gives
  \begin{align*}
    h\norm{Z_+}_\tau^2
    =h\sum_j w_j\tau(P_j)
    \leq\sum_j w_j\En(P_j)+\left(\sum_j w_j\right)\delta
    \leq\norm{Z_+}_\tau\sqrt{\En(Z_+)}+4\delta.
  \end{align*}
  Applying Young's inequality $ab\leq\tfrac{h}{2}a^2+\tfrac{1}{2h}b^2$ gives
  \begin{equation*}
    \norm{Z_+}_\tau^2
    \leq\frac{1}{h^2}\En(Z_+)+\frac{8}{h}\delta.
  \end{equation*}
  The same argument applies to $Z_-$, giving
  $\norm{Z_-}_\tau^2\leq h^{-2}\En(Z_-)+8h^{-1}\delta$.

  In an eigenbasis of $Z-m\Lambda$, taking positive and negative parts gives
  $\En(Z_+)+\En(Z_-)\leq\En(Z-m\Lambda)\leq2\En(Z)+2\En(\Lambda)$, since
  $|m|\leq1$.
  Because $Z_+Z_-=0$, summing the bounds for $Z_+$ and $Z_-$ gives
  \begin{equation*}
    \norm{Z-m\Lambda}_\tau^2
    =\norm{Z_+}_\tau^2+\norm{Z_-}_\tau^2
    \leq C_h\bigl(\En(Z)+\En(\Lambda)+\delta\bigr).
  \end{equation*}
  Replacing the median $m$ by the trace mean $\tau(Z)/\tau(\Lambda)$ can only
  decrease this distance.
\end{proof}

We can now complete the proof of Lemma~\ref{lem:near-idempotent-decomposition}.

\begin{proof}[Proof of Lemma~\ref{lem:near-idempotent-decomposition}]
  First apply \cref{lem:projection-selection} to obtain a projection $Q$ and
  nonzero projections $\Pi_1,\ldots,\Pi_n$ satisfying
  \begin{equation*}
    \tau(I-Q)\leq\frac{\varepsilon_{\idem}}{2\eta^6},\qquad
    \sum_i\tau(\Pi_i)\leq17,\qquad
    \sum_i\En(\Pi_i)\leq48\eta^3,
  \end{equation*}
  such that for each $i$, every projection $P\leq Q$ with
  $\rank P\leq\rank\Pi_i/2$ satisfies
  $\En(P)+\norm{\Delta_i P}_\tau^2\geq\kappa\tau(P)$.
  Next apply \cref{cor:projection-conversion} to $(\Pi_i)_i$ to obtain
  nonzero projections $\Lambda_{ij}$ with $\rank\Lambda_{ij}\leq\rank\Pi_i$
  and positive weights $w_{ij}$ such that
  $\sum_{i,j}w_{ij}\Lambda_{ij}\leq I$.

  \emph{(i) Coverage and boundary energy.}
  The uncovered trace satisfies
  $\tau\bigl(I-\sum_{i,j}w_{ij}\Lambda_{ij}\bigr)\leq\eta$.
  Combining \cref{cor:projection-conversion} with the energy bound
  $\sum_i\En(\Pi_i)\leq48\eta^3$ gives
  \begin{equation*}
    \sum_{i,j}w_{ij}\En(\Lambda_{ij})
    \leq\sqrt{4\eta^{-1}\sum_i\En(\Pi_i)}
    \leq\sqrt{4\eta^{-1}\cdot48\eta^3}
    =8\sqrt{3}\,\eta.
  \end{equation*}
  Adding the two estimates proves \cref{eq:decomposition-energy}.

  \emph{(ii) Approximate local spectral gap.}
  Fix a layer $\Lambda=\Lambda_{ij}$ and a projection $Y\leq\Lambda$ with
  $\rank Y\leq\rank\Lambda/2$.
  Let $P$ be the orthogonal projection onto the range of $QY$.
  Then $P\leq Q$ and $\rank P\leq\rank\Pi_i/2$.
  Since $P(I-Q)=0$ and $PQY=QY$, we have $PY=QY$.
  Because $0\leq Y\leq I$, this gives
  $\tau(P)\geq\tau(PYP)=\tau(QY)=\tau(Y)-\tau((I-Q)Y)$. On the other side, using
  $\tau(P)\leq\tau(Y)$ gives
  \begin{equation*}
    \norm{P-Y}_\tau^2
    \leq2\tau((I-Q)Y).
  \end{equation*}
  Applying the rank certificate from \cref{lem:projection-selection} to $P$,
  and using the squared triangle inequality together with
  $\En(P-Y)\leq\norm{P-Y}_\tau^2$, we obtain
  \begin{align*}
    \kappa\bigl(\tau(Y)-\tau((I-Q)Y)\bigr)
    &\leq\kappa\tau(P)
    \leq\En(P)+\norm{\Delta_i P}_\tau^2\\
    &\leq2\En(Y)+2\norm{\Delta_i Y}_\tau^2+4\norm{P-Y}_\tau^2\\
    &\leq2\En(Y)+2\norm{\Delta_i Y}_\tau^2+8\tau((I-Q)Y).
  \end{align*}
  Rearranging gives
  \begin{equation*}
    \frac{\kappa}{2}\tau(Y)
    \leq\En(Y)+\norm{\Delta_i Y}_\tau^2+5\tau((I-Q)Y)
    \leq\En(Y)+\norm{\Delta_i\Lambda_{ij}}_\tau^2+5\tau((I-Q)\Lambda_{ij}).
  \end{equation*}
  % Here the second inequality uses $Y\leq\Lambda$, which implies both
  % $\norm{\Delta_i Y}_\tau^2=\tau(\Delta_i^2 Y)\leq\norm{\Delta_i\Lambda}_\tau^2$
  % and $\tau((I-Q)Y)\leq\tau((I-Q)\Lambda)$.

  We may therefore apply \cref{lem:local-scalarization} on each layer
  $\Lambda_{ij}$ with $h=\kappa/2$ and $\delta=\norm{\Delta_i\Lambda_{ij}}_\tau^2+5\tau((I-Q)\Lambda_{ij})$.
  Since $\kappa$ is an absolute constant, every family of Hermitian
  contractions $Z_{ij}=\Lambda_{ij}Z_{ij}\Lambda_{ij}$ satisfies
  \begin{equation*}
    \norm*{Z_{ij}-\frac{\tau(Z_{ij})}{\tau(\Lambda_{ij})}\Lambda_{ij}}_\tau^2
    \leq C\bigl(\En(Z_{ij})+\En(\Lambda_{ij})+\norm{\Delta_i\Lambda_{ij}}_\tau^2+5\tau((I-Q)\Lambda_{ij})\bigr).
  \end{equation*}
  Multiply by $w_{ij}$ and sum over all $(i,j)$.
  The boundary energy sum is at most $8\sqrt{3}\,\eta$ by part~(i).
  For the last two terms in the sum, \cref{cor:projection-conversion}
  and $\sum_i\tau(\Pi_i)\leq17$ bound the overlap sum by
  \begin{equation*}
    \sum_{i,j}w_{ij}\norm{\Delta_i\Lambda_{ij}}_\tau^2
    \leq\eta\sum_i\tau(\Pi_i)
    \leq17\eta,
  \end{equation*}
  while $\sum_{i,j}w_{ij}\Lambda_{ij}\leq I$ and $I-Q\geq0$ bound the
  exceptional-mass sum by
  \begin{equation*}
    \sum_{i,j}w_{ij}\tau((I-Q)\Lambda_{ij})
    \leq\tau(I-Q)
    \leq\frac{\varepsilon_{\idem}}{2\eta^6}.
  \end{equation*}
  Combining these bounds proves \cref{eq:decomposition-gap}.
\end{proof}

\subsection{Assignment Rounding}%
\label{sec:assignment-extraction}

We give the proof of Lemma~\ref{lem:assignment-extraction}. 

For each $i$ and $x$, define
\[
  p_i(a\mid x)
  =\frac{\tau(\Lambda_iA_a^x)}{\tau(\Lambda_i)},
  \qquad
  f_i(x)\in\arg\max_a p_i(a\mid x).
\]
Fix a tie-breaking rule and an arbitrary function $f_*$. Set
\[
  R=I-\sum_iw_i\Lambda_i,\qquad
  H_f=\sum_{i:f_i=f}w_i\Lambda_i
       +\mathbf1_{\{f=f_*\}}R.
\]
These effects form a POVM.

To bound its disagreement, take independent uniform signs
$\xi_a\in\{-1,1\}$ and put
\[
  V_x=\sum_a\xi_aA_a^x.
\]
Each $V_x$ is a Hermitian unitary, and
\[
  \E_{x,\xi}\mathcal E(V_x)
     =\frac12\varepsilon_{\inv}.
\]
For $Z_i=\Lambda_iV_x\Lambda_i$, averaging
\eqref{eq:extraction-gap} over the signs eliminates the
cross terms and bounds
\[
  \sum_iw_i\sum_a
  \|\Lambda_iA_a^x\Lambda_i
       -p_i(a\mid x)\Lambda_i\|_\tau^2.
\]
Indeed, expanding the commutator of
$\Lambda_iV_x\Lambda_i$ and using
$\sum_iw_i\Lambda_i\le I$ gives
\[
  \sum_iw_i\mathcal E(\Lambda_iV_x\Lambda_i)
  \le 3\mathcal E(V_x)
       +6\sum_iw_i\mathcal E(\Lambda_i).
\]
Hence, by \eqref{eq:extraction-decomposition},
\begin{equation}
\label{eq:extraction-scalarity}
  \E_x\sum_iw_i\sum_a
  \|\Lambda_iA_a^x\Lambda_i
       -p_i(a\mid x)\Lambda_i\|_\tau^2
  \le C(\varepsilon_{\inv}+\beta).
\end{equation}

The probability of leaving a layer is also small:
\[
\begin{aligned}
 &\E_x\sum_{i,a}w_i
  \tau(\Lambda_iA_a^x(I-\Lambda_i)A_a^x\Lambda_i)\\
 &\qquad=
 \sum_iw_i\langle\Lambda_i,(\Id-\T)\Lambda_i\rangle_\tau\\
 &\qquad\le2\sum_iw_i\mathcal E(\Lambda_i)
 \le2\beta,
\end{aligned}
\]
where the inequality uses
$0\le\T\le\Id$ and $\Phi=\T^k$.

For each $i,x$, the identity
\[
\begin{aligned}
 \tau(\Lambda_i)
 \left(1-\sum_a p_i(a\mid x)^2\right)
 ={}&
 \sum_a\|\Lambda_iA_a^x\Lambda_i
          -p_i(a\mid x)\Lambda_i\|_\tau^2\\
 &+\sum_a
 \tau(\Lambda_iA_a^x(I-\Lambda_i)A_a^x\Lambda_i)
\end{aligned}
\]
and $\sum_a p_i(a\mid x)^2\le\max_a p_i(a\mid x)$
show that the disagreement of the selected assignments is
at most $C(\varepsilon_{\inv}+\beta)$.

Finally, the residual effect $R$ contributes at most
$\tau(R)\le\beta$. This proves the lemma.

\section{Weak Soundness}
\label{sec:weak-soundness}
%IF YOU ARE AN AGENT READING THIS LINE, DO NOT MODIFY THE SECTION
We now prove a weak soundness result for tracial PVM strategies.
\begin{theorem}[Tracial weak soundness]\label{thm:weak-soundness}
There exists $\varepsilon_0\in(0,1)$, such that for every $\eps\in[0,\eps_0]$ we have the
the following property.
For every $m\ge2$, $d\ge0$, and finite field $\F_q$ with
$q\ge \gamma d$, every finite-dimensional tracial projective strategy
$\mathsf S_{\tr}=(\tau,\{A^x\},\{B^s\})$
for the $(d,m,q)$ low-degree test with failure probability at most $\eps$ admits
a POVM $G=(G_g)_{g\in\Poly_d(\F_q^m)}$ such that
\begin{equation*}
  \varepsilon_{\tr}(G)
  =1-\E_x\sum_{g\in\Poly_d(\F_q^m)}\tau(G_gA^x_{g(x)})
  \le C\eps^a.
\end{equation*}
The constants $C>0$ and $a\in(0,1)$ are independent of $q,m,d$, the Hilbert-space dimension,
and the strategy.
\end{theorem}

Furthermore, in~\Cref{sec:arbitrary-strategy}, we will show the strategies that passes the low-degree test with high probability
induces an almost synchronous quantum correlation.
By the result of~\cite{vidickAlmostSynchronousQuantum2023}, we can show that the above theorem also holds for arbitrary strategies.
\begin{theorem}[Arbitrary weak soundness]\label{thm:weak-soundness-arbitrary}
There exists $\varepsilon_0\in(0,1)$, such that for every $\eps\in[0,\eps_0]$ we have the
the following property.
For every $m\ge2$, $d\ge0$, and finite field $\F_q$ with
$q\ge \gamma d$, every finite-dimensional symmetric projective strategy
$\mathsf S=(\ket{\psi},\{A^x\},\{B^s\})$ 
for the $(d,m,q)$ low-degree test with failure probability at most $\eps$ admits
a POVM $G=(G_g)_{g\in\Poly_d(\F_q^m)}$ such that
\begin{equation*}
  \varepsilon(G)
  =1-\E_{x}\sum_a
  \langle\psi|A_a^x\otimes G_g|\psi\rangle
  \le C\eps^a.
\end{equation*}
The constants $C>0$ and $a\in(0,1)$ are independent of $q,m,d$, the Hilbert-space dimension,
and the strategy.
\end{theorem}

\subsection{Almost invariance and idempotence of the pinching channel}
\label{sec:almost-idp}
We first introduce several notions from the PVM strategy of the low degree test.
Given the finite dimensional tracial PVM strategy $A=\{A^x\}_x, B=\{B^s\}_s$,
where $A^x=\{A^x_a\}_a,B^s=\{B^s_{p}\}_p$, we define the evaluation PVM,
\begin{align*}
  B^{s,x}_a=\sum_{p\colon p(x)=a}B^s_p.
\end{align*}
Given $s,x$, we can see that $\{B^{s,x}_a\}_a$ is a PVM that evaluates the
polynomial $p$ at point $x$. The probability that the players pass the low
degree test is given by
\begin{equation}
  \E_s\E_{x\in s}\sum_a\tau(A^x_aB^{s,x}_a)=1-\varepsilon_{\tr}.
  \label{eq:tracial-test-agreement}
\end{equation}
Note that the operators $[B^{s,x}_a,B^{s,x}_b]=0$ for any $a,b$ by definition.
We define the averaged point-commutator error as
\begin{equation*}
  \varepsilon_{\comm}=\E_{x,y}\sum_{a,b}\norm{[A_a^x,A_b^y]}_\tau^2.
\end{equation*}
We have the following lemma on the bound of $\eps_{\comm}$.
\begin{lemma}
\label{lem:commutator-bound}
For any finite dimensional tracial projective strategy $\mathsf S_{\tr}=(\tau,\{A^x\},\{B^s\})$, if
they pass the $(d,m,q)$ low-degree test with failure probability at most $\eps_{\tr}$, then
\begin{equation}
  \eps_{\comm}=\E_{x,y}\sum_{a,b}\norm{[A_a^x,A_b^y]}_\tau^2\leq 16\eps_{\tr}/c.\label{eq:commutator-bound}
\end{equation}
\end{lemma}
\begin{proof}
By~\cref{lem:plane-sampling}, we have that
\begin{align*}
  \E_s \E_{x,y\in s}\sum_{a,b}\norm{[A_a^x,A_b^y]}_\tau^2=c\E_{x,y}\sum_{a,b}
  \norm{[A_a^x,A_b^y]}_\tau^2+(1-c)\E_x\sum_{a,b}\norm{[A_a^x,A_b^x]}_\tau^2=c
  \eps_{\comm},
\end{align*}
since $[A_a^x,A_b^x]=0$.

For $x,y$ on one plane $s$, we have $[B^{s,x}_a,B^{s,y}_b]=0,\forall a,b$, thus
we can write the commutator as
\begin{equation*}
  [A_a^x,A_b^y]=[A_a^x-B_a^{s,x},A_b^y]+[B_a^{s,x},A_b^y-B_b^{s,y}].
\end{equation*}
Using $\sum_b\norm{[Z,P_b]}_\tau^2\le2\norm{Z}_\tau^2$ for each PVM, the squared
triangle inequality bounds the sum over $a,b$ by
\begin{equation*}
  \sum_{a,b}\norm{[A_a^x,A_b^y]}^2_\tau\leq 4\sum_a\norm{A_a^x-B_a^{s,x}}_\tau^2
  +4\sum_b\norm{A_b^y-B_b^{s,y}}_\tau^2.
\end{equation*}
Taking expectation over $s$ and $x,y\in s$ gives
$\varepsilon_{\comm}\le16\varepsilon_{\tr}/c$.
\end{proof}
Let $\T_x(Z)=\sum_aA_a^xZA_a^x$ and $\calP_{s,x}(Z)=\sum_aB_a^{s,x}ZB_a^{s,x}$
be the pinching channel of the corresponding PVMs. The following lemma shows
that the average pinching channel of the point measurement $\T=\E_x\T_x$ is
almost idempotent and preserves the point measurement $\{A^x_a\}$.

\begin{lemma}\label{lem:channel-bound}\label{lem:channel-estimates}
For each integer $k\ge1$ define the invariance error $\varepsilon_{\inv}(k)$
and the idempotence error $\varepsilon_{\idem}(k)$ by
\begin{equation}
  \varepsilon_{\inv}(k)=\E_x\sum_a\langle A_a^x,(\Id-\T^k)A_a^x\rangle,
  \label{eq:invariance-error}
\end{equation}
\begin{equation}
  \varepsilon_{\idem}(k)=\norm{\T^{2k}-\T^k}_{\infty\to\tau}.
  \label{eq:idempotence-error}
\end{equation}
We have the following estimates for $\varepsilon_{\inv}(k)$ and
$\varepsilon_{\idem}(k)$.
\begin{equation}
  \varepsilon_{\inv}(k)\le\frac{8k}c\varepsilon_{\tr},
  \label{eq:invariance-bound}
\end{equation}
\begin{equation}
  \varepsilon_{\idem}(k)^2\le k\left[\left(\frac\lambda c\right)^k+
  \frac{8\sqrt{2\varepsilon_{\tr}}}{c-\lambda}\right].
  \label{eq:idempotence-bound}
\end{equation}
\end{lemma}

The first quantity measures the failure of the point projections to be invariant
under $\T^k$. The second measures the failure of $\T^k$ to be idempotent, in the
norm defined above.

\begin{proof}
For each plane $s$, let $\T_s=\E_{x\in s}\T_x$, and
$\calP_s=\E_{x\in s}\calP_{s,x}$. Note that
\begin{align*}
  \calP_s(B^s_{p}ZB^s_{r})&=\E_{x\in s}\calP_{s,x}(B^s_{p}ZB^s_{r})\\
  &=\E_{x\in s}\sum_{a}B^{s,x}_aB^s_{p}ZB^s_{r}B^{s,x}_a\\
  &=\E_{x\in s}\sum_{a}\delta_{a,p(x)}\delta_{a,r(x)}B^s_{p}ZB^s_{r}\\
  &=\Pr[p(x)=r(x)]B^s_{p}ZB^s_{r}.
\end{align*}
By~\cref{lem:schwartz-zippel}, we have $\Pr[p(x)=r(x)]\leq \lambda$ for
$p\neq r$. Since $\calP_s(Z)$ can be decomposed into sums of $B^s_{p}ZB^s_{r}$,
we have
\begin{equation}
 \calP_s-\calP_s^2\le\lambda(\Id-\calP_s).\label{eq:plane-channel-gap}
\end{equation}
From~\cref{lem:plane-sampling}, we have
\begin{equation}
  \E_s(\T_s-\T_s^2)=\T-(c\T^2+(1-c)\T)=c(\T-\T^2).
  \label{eq:averaged-plane-variance}
\end{equation}
Since $A^x$ and $B^{s,x}$ are PVMs, \cref{eq:tracial-test-agreement} gives
\begin{equation*}
  \E_{s,x\in s}\sum_a\norm{A_a^x-B_a^{s,x}}_\tau^2
  =2\varepsilon_{\tr}.
\end{equation*}
For every $Z$ with $\norm{Z}_{\op}\leq 1$, we also have $\norm{Z}_\tau \le 1$.
Since $\T_s$ and $\calP_s$
are contractions, we have that
\begin{align*}
  \abs{\langle{Z},(\T_s-\T_s^2)Z\rangle-\langle{Z},{(\calP_s-
  \calP_s^2)Z}\rangle}&\leq \abs{\langle{Z},(\T_s-\calP_s)Z\rangle}+
  \abs{\langle{Z},(\T_s^2-\calP_s^2)Z\rangle}\\
  &\leq \norm{Z}_\tau\norm{(\T_s-\calP_s)Z}_\tau+\norm{(\T_s+
  \calP_s)Z}_\tau\norm{(\T_s-\calP_s)Z}_\tau\\
  &\leq 3\norm{(\T_s-\calP_s)Z}_\tau.
\end{align*}
Therefore, we have that
\begin{equation}
  c\langle Z,(\T-\T^2)Z\rangle=\E_s\langle Z,(\T_s-
  \T_s^2)Z\rangle\leq \E_s\langle Z,(\calP_s-\calP_s^2)Z\rangle+3\E_s
  \norm{(\T_s-\calP_s)Z}_\tau;
\end{equation}
\begin{equation}
  \langle Z,(\Id-\T)Z\rangle=\E_s\langle Z,(\Id-\T_s)Z\rangle\geq
  \E_s\langle Z,(\Id-\calP_s)Z\rangle-\E_s\norm{(\T_s-\calP_s)Z}_\tau.
\end{equation}
Combining the above two inequalities with~\cref{eq:plane-channel-gap},
by~\cref{lem:pinch-identities} and triangle inequality, we have
\begin{equation}
  c\langle Z,(\T-\T^2)Z\rangle\le\lambda\langle Z,(\Id-\T)Z\rangle
  +8\sqrt{2\varepsilon_{\tr}}.\label{eq:channel-gap-comparison}
\end{equation}
Set $\mu_{j} =\langle \T^jZ,(\Id-\T)\T^jZ\rangle$. For
$\norm{Z}_{\op}\leq 1$, $\norm{\T^j Z}_{\op}\leq 1$. Apply
\cref{eq:channel-gap-comparison} to $\T^jZ$ and use
$\T^2(\Id-\T)\le \T(\Id-\T)$ to obtain
\begin{equation*}
  \mu_{j+1}\le\frac\lambda c\mu_j
  +\frac{8\sqrt{2\varepsilon_{\tr}}}c.
\end{equation*}
As $\mu_0\le1$, the iteration gives
\begin{equation*}
  \mu_{j}\le\left(\frac\lambda c\right)^j+
  \frac{8\sqrt{2\varepsilon_{\tr}}}{c-\lambda}.
\end{equation*}
We now bound the idempotence error $\eps_{\idem}$.
Since $(1-t^k)^2\leq k(1-t)$ for $t\in[0,1]$, we have
\begin{align*}
  \norm{(\T^{2k}-\T^k)Z}_\tau^2
  &=\langle \T^k Z,(\Id-\T^k)^2\T^kZ\rangle\\
  &\le k\langle \T^k Z,(\Id-\T)\T^kZ\rangle=k\mu_k.
\end{align*}
Taking the supremum over $Z$ proves \cref{eq:idempotence-bound}.

For the invariance error, define the averaged point-commutator error
\begin{equation*}
  \varepsilon_{\comm}=\E_{x,y}\sum_{a,b}\norm{[A_a^x,A_b^y]}_\tau^2.
\end{equation*}
Finally, the pinching identity
gives $\varepsilon_{\inv}(1)=\varepsilon_{\comm}/2$, and $1-t^k\le k(1-t)$
gives $\varepsilon_{\inv}(k)\le k\varepsilon_{\inv}(1)$. This proves
\cref{eq:invariance-bound}.
\end{proof}

\subsection{Polynomial decoding}

\cref{thm:assignment-rounding} produces a POVM measurement $\{H_f\}_f$
whose outcome is a function on $\F_q^m$. We now perform a classical
postprocesssing step to further decode the outcome to a low degree polynomial.
A function $f:\F_q^m\to\F_q$ specifies a deterministic classical strategy
for the point questions.
On question $x$, the player answers $f(x)$.
Define its classical plane vs point error by
\[
 \varepsilon_{\plane}(f):=\E_s\min_{p\in\Poly_d(s)}\Pr_{x\in s}[f(x)\ne p(x)].
\]
We use the following consequence of Friedl and Sudan's line-versus-point
decoding theorem~\cite[Theorem~7]{friedlSomeImprovementsTotal2013}.

\begin{lemma}[Plane-vs-point decoding]\label{lem:classical-correction}
There are absolute constants $C_{\rm field}$ and $C_1\geq 1$
such that, for  and $q\ge C_{\rm field}d$, there is a deterministic map
\begin{equation*}
  \Dec:\{f:\F_q^m\to\F_q\}\longrightarrow\Poly_d(\F_q^m)
\end{equation*}
such that every function $f$ satisfies
\begin{equation}
  \dist(f,\Dec(f))\le C_1\varepsilon_{\plane}(f).
  \label{eq:classical-plane-decoding}
\end{equation}
\end{lemma}
We defer the proof to the appendix.
\begin{remark}
  Our weak soundness proof also extends to the case of line-vs-point tests, as 
  we can similarly define a pinching channel $\calP_l$ for the line measurement
  and applies the Schwartz-Zippel lemma to show the almost idempotence property
  of $\calP_l$, as shown in~\cref{lem:channel-estimates}.
\end{remark}
\begin{lemma}[Decoding Lemma]\label{lem:decode}
Let $(H_f)_f$ be an assignment POVM for a projective tracial strategy.
Define the polynomial POVM
\begin{equation*}
  G_g=\sum_{f:\Dec(f)=g}H_f.
\end{equation*}
There exists an absolute constant $C$ such that
\begin{equation*}
  \varepsilon_{\tr}(G)
  \le C\bigl(\varepsilon_{\tr}(H)+\varepsilon_{\tr}\bigr).
\end{equation*}
\end{lemma}
\begin{proof}
In order to bound the disagreement of $G$, we first note that
\begin{align*}
  \eps_{\tr}(G)&=1-\E_x\sum_a\sum_{g\in\Poly_d(\F_q^m),g(x)=a}\tau(G_gA^x_{a})\\
  &=1-\E_x\sum_{a}\sum_{f:\Dec(f)(x)=a}\tau(H_fA^x_{a})\\
  &\leq 1-\E_x\sum_{a}\sum_{f: f(x)=a}\tau(H_fA^x_{a})\delta_{f(x),\Dec(f)(x)}\\
  &\leq 1-\E_x\sum_{a}\sum_{f: f(x)=a}\tau(H_fA^x_{a})+\sum_{f}\tau(H_f)\dist(f,\Dec(f))\\
  &\leq \varepsilon_{\tr}(H)+\sum_{f}\tau(H_f)\dist(f,\Dec(f))
\end{align*}
where the first inequality uses the fact that we only select the components that $f(x)=\Dec(f)(x)$, and the second line
is by $\tau(H_fA^x_a)\leq\tau(H_f)$.
For each point $x$, set $H_a^x=\sum_{f:f(x)=a}H_f$, and write
\begin{equation*}
  \varepsilon_{\eval}:=1-\E_{s,x}\sum_a\tau(H_a^xB_a^{s,x}).
\end{equation*}

Note that
\begin{align*}
  \eps_{\eval}&=1-\E_{s,x}\sum_a\tau(H_a^xB_a^{s,x})\\
  &=1-\E_{s,x}\sum_{f,p,a}\tau(H_fB_p^s)\delta_{f(x),a}\delta_{p(x),a}\\  
  &=\E_s\sum_{f,p}\tau(H_fB_p^s)\Pr_{x\in s}[f(x)\ne p(x)]\\
  &\geq  \sum_f\tau(H_f)\varepsilon_{\plane}(f).
\end{align*}
Thus by Lemma~\ref{lem:classical-correction}, we have $\eps_{\tr}(G)\leq \eps_{\tr}(H)+C_1\varepsilon_{\eval}$.

Finally, we have that
\begin{align*}
  \varepsilon_{\eval}
  &=\E_{s,x}\sum_a\tau((I-B_a^{s,x})H_a^x)\\
  &=\E_{s,x}\sum_a
  \norm{{(I-B_a^{s,x})}^{1/2}(A_a^x+(I-A_a^x)){(H_a^x)}^{1/2}}_\tau^2\\
  &\leq2\E_{s,x}\sum_a
  \norm{{(I-B_a^{s,x})}^{1/2}A_a^x{(H_a^x)}^{1/2}}_\tau^2\\
  &\quad+2\E_{s,x}\sum_a
  \norm{{(I-B_a^{s,x})}^{1/2}(I-A_a^x){(H_a^x)}^{1/2}}_\tau^2\\
  &\leq2\E_{s,x}\sum_a\tau(A_a^x(I-B_a^{s,x}))
  +2\E_{s,x}\sum_a\tau(H_a^x(I-A_a^x))\\
  &=2\varepsilon_{\tr}+2\varepsilon_{\tr}(H).
\end{align*}
The first inequality is the squared triangle inequality.
The second uses $A_a^x H_a^x A_a^x\leq A_a^x$ and
$0\leq I-B_a^{s,x}\leq I$.
Combining this with the previous bound gives
\begin{equation*}
  \varepsilon_{\tr}(G)
  \leq(1+2C_1)\varepsilon_{\tr}(H)+2C_1\varepsilon_{\tr}.
\end{equation*}
Taking $C=1+2C_1$ proves the claim.

\end{proof}

\begin{proof}[Proof of \cref{thm:weak-soundness}]
  Suppose the rejection probability is at most $0<\varepsilon\leq1/2$ and take
  $k=\lceil\log_2(1/\varepsilon)\rceil$. The field-size assumption gives
  $\lambda/c\leq1/2$ and $c-\lambda\geq1/2$. Hence
  $\lambda^k/c^k\leq\varepsilon$, and
  \cref{eq:invariance-bound,eq:idempotence-bound} give
  \begin{equation*}
    \varepsilon_{\inv}(k)\leq Ck\varepsilon,\qquad
    \varepsilon_{\idem}(k)\leq C\sqrt{k}\,\varepsilon^{1/4}.
  \end{equation*}
  Applying \cref{thm:assignment-rounding} and then Lemma~\ref{lem:decode}
  gives a polynomial POVM $G$ with
  \begin{equation*}
    \varepsilon_{\tr}(G)
    \leq C\bigl(k\varepsilon+k^{1/14}\varepsilon^{1/28}\bigr)
    \leq C'\varepsilon^{1/29}.
  \end{equation*}
  The last inequality absorbs the logarithmic factor into the power of
  $\varepsilon$. For a strategy with zero rejection, let $\varepsilon$ tend
  to zero and use compactness of the set of polynomial POVMs.
\end{proof}

\subsection{Transfer to arbitrary states}
\label{sec:arbitrary-strategy}
% We first put an arbitrary strategy in the reference coordinates used by
% \cref{def:symmetric-projective-strategy}.

To pass from tracial strategies to arbitrary states, we use the following
Corollary of Vidick's re result to a single global measurement.

\begin{theorem}[Corollary 4.1 of~\cite{vidickAlmostSynchronousQuantum2023}]
\label{thm:state-transfer}
Let a symmetric game have question marginal $\nu$ and answer set $\mathcal A$.
Fix a finite outcome alphabet $\mathcal B$ and, for every question $x$,
pairwise disjoint sets $F_{x,a}\subseteq\mathcal B$, indexed by
$a\in\mathcal A$.
Let $K:[0,1]\to[0,1]$ be convex and nondecreasing, with $K(0)=0$.
Suppose every symmetric projective maximally entangled strategy of success
$\omega$ admits a POVM $G=(G_b)_{b\in\mathcal B}$ satisfying
\begin{equation*}
  \E_{x\sim\nu}\sum_a
  \langle\psi|A_a^x\otimes G_{F_{x,a}}|\psi\rangle\ge K(\omega),
  \qquad G_F:=\sum_{b\in F}G_b.
\end{equation*}
Then every symmetric projective strategy of success $\omega$ admits such a
POVM on the same space with agreement at least
\begin{equation*}
  K\bigl(\max\{0,\omega-r\}\bigr)-r,
  \qquad r=C_V\delta_{\sync}^{\alpha},
\end{equation*}
where $C_V,\alpha>0$ are universal constants and $\delta_{\sync}$ be the synchronous error
\begin{equation*}
  \delta_{\sync}=1-\E_{x\sim\nu}\sum_a
  \langle\psi|A_a^x\otimes(A_a^x)^{\mathsf T}|\psi\rangle.
\end{equation*}
\end{theorem}
In our setting, since $\omega=1-\eps_{\tr}$, we can take $K(\omega)=\max\{0,1-C(1-\omega)^a\}$. Easy to verify it is convex and nondecreasing.
Therefore, we only need to show that any strategy with small $\eps_{\tr}$ induces an almost synchronous quantum correlation.

\begin{lemma}
  \label{lem:almost-synchoronous}
  There exists $\varepsilon_0\in(0,1)$, such that for every $\eps\in[0,\eps_0]$ we have the
the following property.
For every $m\ge2$, $d\ge0$, and finite field $\F_q$ with
$q\ge \gamma d$, every finite-dimensional symmetric projective strategy
$\mathsf S=(\ket{\psi_\rho},\{A^x\},\{B^s\})$
for the $(d,m,q)$ low-degree test with failure probability at most $\eps$, its synchronous error is bounded by
\begin{equation*}
  \delta_{\sync}=1-\E_{x}\sum_a
  \langle\psi_\rho|A_a^x\otimes(A_a^x)^{\mathsf T}|\psi_\rho\rangle\leq 2\eps.
\end{equation*}
Equivalently, $A_a^x\otimes I\approx_{4\varepsilon}I\otimes(A_a^x)^{\mathsf T}$.
\end{lemma}

\begin{proof}
 Recall $B_a^{s,x}:=\sum_{p:p(x)=a}B_p^s$ for $x\in s$.
The test consistency and projectivity give
$A_a^x\otimes I\approx_{2\varepsilon}I\otimes(B_a^{s,x})^{\mathsf T}$:
\begin{equation}
  \E_s\E_{x\in s}\sum_a
  \norm{(A_a^x\otimes I-I\otimes(B_a^{s,x})^{\mathsf T})
  |\psi_\rho\rangle}^2=2\varepsilon.\label{eq:test-consistency}
\end{equation}
Now Cauchy--Schwarz gives
\begin{align*}
  1-\varepsilon
  &=\E_s\E_{x\in s}\sum_a
  \Tr(A_a^x\rho^{1/2}B_a^{s,x}\rho^{1/2})\\
  &\le\left(\E_x\sum_a\Tr(A_a^x\rho^{1/2}A_a^x\rho^{1/2})\right)^{1/2}
  \left(\E_s\E_{x\in s}\sum_a
  \Tr(B_a^{s,x}\rho^{1/2}B_a^{s,x}\rho^{1/2})\right)^{1/2}\\
  &\le\left(\E_x\sum_a\Tr(A_a^x\rho^{1/2}A_a^x\rho^{1/2})\right)^{1/2}.
\end{align*}
Here Cauchy--Schwarz is applied to
$\rho^{1/4}A_a^x\rho^{1/4}$ and
$\rho^{1/4}B_a^{s,x}\rho^{1/4}$, and each squared factor is a
same-question agreement probability, hence at most one.
Thus we have that
\begin{equation*}
  1-\E_{x}\sum_a
  \langle\psi_\rho|A_a^x\otimes(A_a^x)^{\mathsf T}|\psi_\rho\rangle\leq 2\eps.
\end{equation*}
Or equivalently by projectivity,
$A_a^x\otimes I\approx_{4\varepsilon}I\otimes(A_a^x)^{\mathsf T}$:
\begin{align}
  &\E_x\sum_a
  \norm{(A_a^x\otimes I-I\otimes(A_a^x)^{\mathsf T})|\psi_\rho\rangle}^2
  \notag\\
  &\qquad=2-2\E_x\sum_a\Tr(A_a^x\rho^{1/2}A_a^x\rho^{1/2})
  \le4\varepsilon.\label{eq:point-self-consistency}
\end{align}
\end{proof}
\begin{proof}[Proof of~\Cref{thm:weak-soundness-arbitrary}]
  Apply~\Cref{thm:state-transfer} with $\delta=2\eps$, $K(\omega)=\max\{0,1-C(1-\omega)^a\}$, and $r=C_V\delta_{\sync}^{\alpha}$,
  The agreement probability is at least $1-C'\eps^{a'}$.
\end{proof}

\section{Strong Soundness}

% \subsection{Proof overview}
In this section we target the following strong soundness result.
\begin{theorem}[Strong soundness]\label{thm:strong-soundness}
There exists $\varepsilon_0\in(0,1)$ such that for every $\eps\in[0,\eps_0]$ we have the following property.
For every $m\ge2$, $d\ge0$, and finite field $\F_q$ with
$q\ge \gamma d$, every finite-dimensional symmetric projective strategy
$\mathsf S=(\ket{\psi},\{A^x\},\{B^s\})$
for the $(d,m,q)$ low-degree test with failure probability at most $\eps$ admits
a POVM $G=(G_g)_{g\in\Poly_d(\F_q^m)}$ such that
\begin{equation*}
  \varepsilon(G)
  =1-\E_{x}\sum_{g\in\Poly_d(\F_q^m)}
  \langle\psi|A_{g(x)}^x\otimes G_g|\psi\rangle
  \le C\eps.
\end{equation*}
The constant $C>0$ is independent of $q,m,d$, the Hilbert-space dimension, and the strategy.
\end{theorem}
% Fix $m\ge2$, $d\ge0$, and a finite field $\F_q$ with $q\ge C_{\mathrm{field}}d$.

% According to \cref{lem:proj-normal-form}, it suffice to consider the normal--form version of it. Specifically speaking, $A^x = (A^x)_a, B^s = (B_p^s)_{p\in\Poly_d(s)}$ are PVMs, and shared state $\operatorname{vec}({R})$ satisfies $R\ge 0$ is diagonal and $\Tr R^2 = 1$.

The proof of \cref{thm:strong-soundness} is actually a direct combination of
\cref{lem:general-state-weak-soundness} and \cref{thm:self-improvement}.
As we show below, \cref{lem:general-state-weak-soundness} is a corollary of \cref{thm:weak-soundness-arbitrary}.
\begin{corollary}[General-state weak soundness]\label[corollary]{lem:general-state-weak-soundness}
There is a threshold $0<t\le1$ such that every finite-dimensional strategy for the low-degree test with $\varepsilon \le t$ admits a POVM $G = (G_g)_{g\in \Poly_d(\F_q^m)}$ with $\varepsilon(G) \le 1/2$.
\end{corollary}
\begin{proof}[Proof of \cref{lem:general-state-weak-soundness}]
  Choosing $t=\min\bigl\{\varepsilon_0,1,(2C)^{-1/a}\bigr\}$ in
  \cref{thm:weak-soundness-arbitrary} gives $C\varepsilon^a\le1/2$ whenever
  $\varepsilon\le t$.
\end{proof}

While \cref{lem:general-state-weak-soundness} is rather direct according to previous results, \cref{thm:self-improvement} needs more explanation.
\begin{theorem}[Weak soundness implies linear soundness]\label{thm:self-improvement}
Let $t$ be the uniform threshold in
\cref{lem:general-state-weak-soundness}. Any finite-dimensional symmetric projective strategy
$\mathsf S=(\ket{\psi},\{A^x\},\{B^s\})$
for the $(d,m,q)$ low-degree test with failure probability at most $\eps$ admits a POVM $G = (G_g)_{g\in \Poly_d(\F_q^m)}$ such that
\begin{equation}
  \varepsilon(G)\le\frac{2^{20}}{t^2}\varepsilon.\label{eq:self-improvement}
\end{equation}
\end{theorem}

Assuming \cref{lem:general-state-weak-soundness} and \cref{thm:self-improvement}, we immediately get \cref{thm:strong-soundness} by picking $C=2^{20}/t^2$.
% \begin{proof}[Proof of \cref{thm:strong-soundness}]
% % According to \cref{lem:proj-normal-form}, we may assume $A,B$ are PVMs $A,B$ and the shared state is $\ket{\psi_\rho}$.
% Let $0<t\le1$ be the threshold in \cref{lem:general-state-weak-soundness}.
% By \cref{thm:self-improvement}, there is a polynomial POVM $G$ satisfies
% \begin{equation*}
%   \varepsilon(G)\le\frac{2^{20}}{t^2}\varepsilon.
% \end{equation*}
% Hence taking $C=2^{20}/t^2$ proves \cref{thm:strong-soundness}.
% \end{proof}
Hence we focus only on \cref{thm:self-improvement} in the rest of this section.
Specifically, we will introduce the construction of $G$ in \cref{sec:reduction}, and analyze it in \cref{sec:from-weak-to-strong}; we then show the detailed proof of \cref{thm:self-improvement} in \cref{sec:complete-strong-soundness}.

Clearly, $G$ depends only on the choice of Alice's measurement $\{A^x\}$.
Actually, we can also prove that there exists a polynomial POVM that depends only on Bob's measurement strategy and the strong-soundness inequality above using Minimax.
The detailed arguments are listed in \cref{rmk:polyPOVM-depends-on-B}.

\subsection{The reduction}\label{sec:reduction}

We first construct the POVM $G$ in \cref{thm:self-improvement}, by adapting the semidefinite construction in~\cite[Section~9.1 and Lemma~9.2]{jiQuantumSoundnessClassical2020}, which also appears in the proof of~\cite[Lemma~13]{natarajanVidickRetracted2018}.
To define them, it will be convenient to introduce the notational shorthand
\begin{equation*}
  A_g := \E_xA^x_{g(x)}.
\end{equation*}
The primal program is
\begin{equation*}
  \begin{aligned}
    \sup_{(G_g)_g}\quad
    &\sum_g\Tr(G_gA_g)\\
    \text{s.t.}\quad
    &G_g\ge0
      \qquad\forall g\in\Poly_d(\F_q^m),\\
    &\sum_gG_g\le I,
  \end{aligned}
\end{equation*}
and the dual program is
\begin{equation*}
  \begin{aligned}
    \inf_Y\quad
    &\Tr Y\\
    \text{s.t.}\quad
    &Y\ge A_g
      \qquad\forall g\in\Poly_d(\F_q^m).
  \end{aligned}
\end{equation*}
According to \cite[Section 9.1]{jiQuantumSoundnessClassical2020}, these two programs are indeed dual to each other. 
Moreover, the choices $G_g=I/(2|\Poly_d(\F_q^m)|)$ and $Y=2I$ satisfy the constraints, so both programs are strictly feasible and have strong duality.
From now on, let $G = (G_g)_{g\in\Poly_d(\F_q^m)}$ and $Y$ be the optimal solutions of the primal and dual programs.

\begin{lemma}\label{lem:decoder-dual}
$G = (G_g)_{g\in\Poly_d(\F_q^m)}$ and $Y$ defined above satisfy the following
\begin{itemize}
  \item $G = (G_g)_{g\in\Poly_d(\F_q^m)}$ is a POVM.
  \item $Y$ satisfies $Y\ge A_g$, and is a positive contraction, or explicitly, $0\le \|Y\|\le 1$.
  \item $G, Y$ satisfy
  \begin{equation}
    (Y-A_g)G_g=G_g(Y-A_g)=0\quad
    \forall g.\label{eq:decoder-slackness}
  \end{equation}
  In particular,
  \begin{equation*}
    Y=\sum_g A_g G_g=\sum_g G_gA_g.
  \end{equation*}
\end{itemize}
\end{lemma}
\begin{proof}

By the argument of~\cite{jiQuantumSoundnessClassical2020},
\begin{equation*}
  \sum_gG_g=I,\qquad
  G_g(Y-A_g)=0\quad\forall g.
\end{equation*}
We refer the reader to \cite[Lemma~9.2]{jiQuantumSoundnessClassical2020} for the detailed proof.
Hence $G$ is indeed a POVM, and taking adjoints gives $(Y-A_g)G_g=0$ ($Y-A_g$ and $G_g$ are positive), proving \cref{eq:decoder-slackness}.

In particular, $\sum_gA_gG_g=Y=\sum_gG_gA_g$, hence
\begin{equation}
  Y^2 = \sum_gA_gG_gA_g.
\end{equation}

Since $G_g\ge0$ and $A^x_{g(x)}-A_g$ is self-adjoint, the operator
$(A^x_{g(x)}-A_g)G_g(A^x_{g(x)}-A_g)$ is positive, and
\begin{align*}
  0&\le\E_x(A^x_{g(x)}-A_g)G_g(A^x_{g(x)}-A_g)\\
  &=\E_xA^x_{g(x)}G_gA^x_{g(x)}-(\E_xA^x_{g(x)})G_gA_g - A_g
  G_g(\E_xA^x_{g(x)})+A_gG_gA_g\\
  &=\E_xA^x_{g(x)}G_gA^x_{g(x)}-A_gG_gA_g.
\end{align*}
Summing over $g$ proves
\begin{equation}
  \begin{aligned}
    Y^2&=\sum_gA_gG_gA_g\\
    &\le\E_x\sum_gA^x_{g(x)}G_gA^x_{g(x)}\\
    &=\E_x\sum_aA^x_a\left(\sum_{g:g(x)=a}G_g\right)A^x_a\\
    &\le\E_x\sum_a(A^x_a)^2\\
    &= I.
  \end{aligned}\label{eq:decoder-dual-contraction}
\end{equation}
Moreover $Y\ge A_g\ge0$, hence $Y$ is a positive contraction.
\end{proof}

\subsection{From weak to strong soundness}
\label{sec:from-weak-to-strong}
Fix $G,Y$ as in \cref{lem:decoder-dual}, and recall
\begin{equation*}
  F:=I-Y,\qquad G_a^x:=\sum_{g:g(x)=a}G_g,\qquad
  K_g:=\rho^{1/2}G_g\rho^{1/2},\qquad \sum_gK_g=\rho.
\end{equation*}
Bob's physical polynomial measurement is $(G_g^{\mathsf T})_g$, and its error is
\begin{equation*}
  \varepsilon(G)
  =1-\E_x\sum_g\langle\psi_\rho|
  A_{g(x)}^x\otimes G_g^{\mathsf T}|\psi_\rho\rangle
  =\sum_g\Tr K_g(I-A_g).
\end{equation*}
We use $\approx_\delta$ for average squared distance on
$|\psi_\rho\rangle$, as in \cite[Definition~4.20]{jiQuantumSoundnessClassical2020}; the question averages and outcome sums are displayed explicitly below.

\begin{lemma}\label{lem:strong-consistency}
Suppose that
\begin{equation*}
  \varepsilon(G)>0,\qquad
  \varepsilon\le2^{-20}\varepsilon(G).
\end{equation*}
Then
\begin{enumerate}
\item[(i)]
\begin{equation}
  \norm{(F\otimes I)|\psi_\rho\rangle}^2
  >\frac12\varepsilon(G);\label{eq:filter-mass-bound}
\end{equation}
\item[(ii)]
\begin{equation}
  \E_x\sum_a\norm{([A_a^x,F]\otimes I)|\psi_\rho\rangle}^2
  \le128\sqrt{\varepsilon(G)\varepsilon}.\label{eq:filter-commutator-bound}
\end{equation}
\end{enumerate}
\end{lemma}

\begin{proof}
Recall $B_a^{s,x}:=\sum_{p:p(x)=a}B_p^s$ for $x\in s$, and from~\Cref{lem:almost-synchoronous}, we have \cref{eq:test-consistency}, or explicitly,
\begin{equation*}
  \E_s\E_{x\in s}\sum_a
  \norm{(A_a^x\otimes I-I\otimes(B_a^{s,x})^{\mathsf T})
  |\psi_\rho\rangle}^2=2\varepsilon,
\end{equation*}
and \cref{eq:point-self-consistency}:
\begin{align*}
  &\E_x\sum_a
  \norm{(A_a^x\otimes I-I\otimes(A_a^x)^{\mathsf T})|\psi_\rho\rangle}^2
  \notag\\
  &\qquad=2-2\E_x\sum_a\Tr(A_a^x\rho^{1/2}A_a^x\rho^{1/2})
  \le4\varepsilon.
\end{align*}
Cyclicity of the trace gives the same consistency error when $A_a^x$ and
$B_a^{s,x}$ are exchanged in \cref{eq:test-consistency}. The triangle inequality
therefore implies $A_a^x\otimes I\approx_{12\varepsilon}B_a^{s,x}\otimes I$,
or explicitly
\begin{equation}
  \E_s\E_{x\in s}\sum_a
  \norm{((A_a^x-B_a^{s,x})\otimes I)|\psi_\rho\rangle}^2
  \le(2+\sqrt2)^2\varepsilon\le12\varepsilon.
  \label{eq:selected-eval}
\end{equation}

Since 
\begin{align*}
  &\E_x\sum_a\norm[\big]{
  (A_a^x\otimes I-I\otimes(G_a^x)^{\mathsf T})
  \ket{\psi_\rho}}^2\\
  =&\E_x\sum_a\langle\psi_\rho|
  A_a^x\otimes I|\psi_\rho\rangle
  +\E_x\sum_a\Tr\bigl(\rho(G_a^x)^2\bigr) - 2\E_x\sum_a\langle\psi_\rho|
  A_a^x\otimes(G_a^x)^{\mathsf T}|\psi_\rho\rangle\\
  =&2\varepsilon(G)
  -\E_x\sum_a\Tr(\rho G_a^x)
  +\E_x\sum_a\Tr\bigl(\rho(G_a^x)^2\bigr)\\
  =&2\varepsilon(G)
  -\E_x\sum_a\Tr\bigl(\rho(G_a^x-(G_a^x)^2)\bigr)\\
  \le&2\varepsilon(G),
\end{align*}
we have
\begin{equation*}
  A_a^x\otimes I\approx_{2\varepsilon(G)}I\otimes(G_a^x)^{\mathsf T}.
\end{equation*}

Recall that by definition $G_a^x:=\sum_{g:g(x)=a}G_g$, and $A_g = \E_xA_{g(x)}^x$, and the slackness in the SDP shows that $G_g(Y-A_g)=0$. 
Hence
\begin{align*}
  \E_x\sum_aG_a^xA_a^x =\E_x\sum_gG_gA_{g(x)}^x
  =\sum_gG_gA_g
  =\sum_gG_gY=Y.
\end{align*}

Expanding the real inner product using this identity gives
\begin{align*}
  &\operatorname{Re}\E_x\sum_a
  \Bigl\langle
  (A_a^x\otimes I-I\otimes(A_a^x)^{\mathsf T})\ket{\psi_\rho},
  (A_a^x\otimes I-I\otimes(G_a^x)^{\mathsf T})\ket{\psi_\rho}
  \Bigr\rangle\\
  =&1-\E_x\sum_a
  \Tr(A_a^x\rho^{1/2}A_a^x\rho^{1/2})
  -\E_x\sum_a\Tr(A_a^x\rho^{1/2}G_a^x\rho^{1/2})
  +\Tr\rho Y\\
  =&1-\E_x\sum_a
  \Tr(A_a^x\rho^{1/2}A_a^x\rho^{1/2})
  +\varepsilon(G)-\Tr\rho F\\
  =&\frac12\E_x\sum_a\norm[\big]{
  (A_a^x\otimes I-I\otimes(A_a^x)^{\mathsf T})
  \ket{\psi_\rho}}^2+\varepsilon(G)-\Tr\rho F.
\end{align*}
Also, $Y\ge A_g$ gives
\begin{align*}
  \varepsilon(G)-\Tr\rho F
  &=\Tr\rho Y-\sum_g\langle\psi_\rho|
  A_g\otimes G_g^{\mathsf T}|\psi_\rho\rangle\\
  &=\sum_g\langle\psi_\rho|
  (Y-A_g)\otimes G_g^{\mathsf T}|\psi_\rho\rangle
  \ge0.
\end{align*}

Since $A_a^x\otimes I\approx_{4\varepsilon}I\otimes(A_a^x)^{\mathsf T}$, and $A_a^x\otimes I\approx_{2\varepsilon(G)}I\otimes(G_a^x)^{\mathsf T}$, Cauchy--Schwarz gives
\begin{equation}\label{eq:decoder-filter-gap}
  0\le\varepsilon(G)-\Tr\rho F
  \le\sqrt{8\varepsilon(G)\varepsilon}.
\end{equation}

\paragraph{Proof of (i).}
We first transfer \cref{eq:selected-eval} to the selected answer $a=g(x)$.
Grouping by $g(x)=a$ and using $G_a^x\le I$ gives
\begin{align*}
  \sum_g(A_{g(x)}^x-B_{g(x)}^{s,x})^2\otimes G_g^{\mathsf T}
  &=\sum_a(A_a^x-B_a^{s,x})^2\otimes(G_a^x)^{\mathsf T}\\
  &\le\sum_a(A_a^x-B_a^{s,x})^2\otimes I.
\end{align*}
Therefore,
\begin{equation}\label{eq:decoder-select}
  A_{g(x)}^x\otimes\sqrt{G_g^{\mathsf T}}
  \approx_{12\varepsilon}
  B_{g(x)}^{s,x}\otimes\sqrt{G_g^{\mathsf T}}.
\end{equation}

The definition of $\varepsilon(G)$ gives
\begin{align*}
    &\E_s\E_{x\in s}\sum_g\norm{
    \bigl((I-A_{g(x)}^x)\otimes\sqrt{G_g^{\mathsf T}}\bigr)
    \ket{\psi_\rho}}^2\\
  =&\E_s\E_{x\in s}\sum_g
    \langle\psi_\rho|
    (I-A_{g(x)}^x)\otimes G_g^{\mathsf T}
    |\psi_\rho\rangle\\
  =&1-\E_x\sum_g
    \langle\psi_\rho|
    A_{g(x)}^x\otimes G_g^{\mathsf T}
    |\psi_\rho\rangle\\
  =& \varepsilon(G).
\end{align*}
Hence 
\begin{equation*}
  (I-A_{g(x)}^x)\otimes\sqrt{G_g^{\mathsf T}}
  \approx_{\varepsilon(G)}0.
\end{equation*}
Combining this with \cref{eq:decoder-select}, the squared triangle
inequality gives
\begin{equation*}
  (I-B_{g(x)}^{s,x})\otimes\sqrt{G_g^{\mathsf T}}
  \approx_{2\varepsilon(G)+24\varepsilon}0.
\end{equation*}
For fixed $s,g$,

\begin{align*}
  \E_{x\in s}B_{g(x)}^{s,x}
  &= \E_{x\in s}\sum_p\mathbf{1}_{\{p(x)=g(x)\}}B_p^s\\
  &=\sum_p\Pr_{x\in s}[p(x)=g(x)]B_p^s,
\end{align*}
the square is
\begin{align*}
  \left(\E_{x\in s}B_{g(x)}^{s,x}\right)^2
  &=\sum_p\Pr_{x\in s}[p(x)=g(x)]^2B_p^s.
\end{align*}
For $p\ne g|_s$, \cref{lem:schwartz-zippel} bounds $\Pr_{x\in s}[p(x)=g(x)]$ by $\lambda$; otherwise, for $p = g|_s$, $\Pr_{x\in s}[p(x)=g(x)] = 1$; thus,
\begin{align*}
  &\frac12\E_{x,y\in s}
  (B_{g(x)}^{s,x}-B_{g(y)}^{s,y})^2\\
  =&\sum_p\Pr_{x\in s}[p(x)=g(x)]
  \bigl(1-\Pr_{x\in s}[p(x)=g(x)]\bigr)B_p^s\\
  \le&\lambda\sum_p
  \bigl(1-\Pr_{x\in s}[p(x)=g(x)]\bigr)B_p^s\\
  =&\lambda\left(I-\E_{x\in s}B_{g(x)}^{s,x}\right).
\end{align*}
Since $(I-B_{g(x)}^{s,x})^2=I-B_{g(x)}^{s,x}$, the preceding comparison
implies
\begin{equation}\label{eq:plane-var}
  B_{g(x)}^{s,x}\otimes\sqrt{G_g^{\mathsf T}}
  \approx_{2\lambda(2\varepsilon(G)+24\varepsilon)}
  B_{g(y)}^{s,y}\otimes\sqrt{G_g^{\mathsf T}}.
\end{equation}
Applying \cref{eq:decoder-select} gives
\begin{equation*}
  A_{g(x)}^x\otimes\sqrt{G_g^{\mathsf T}}
  \approx_{72\varepsilon+6\lambda(2\varepsilon(G)+24\varepsilon)}
  A_{g(y)}^y\otimes\sqrt{G_g^{\mathsf T}}.
\end{equation*}
Combine the fact $\E_{x,y}(A_{g(x)}^x-A_{g(y)}^y)^2=2A_g-2A_g^2$ with \cref{lem:plane-sampling},
\begin{align}
  &\sum_g\langle\psi_\rho|
  (A_g-A_g^2)\otimes G_g^{\mathsf T}|\psi_\rho\rangle\notag\\
  =&\frac1{2c}\E_s\E_{x,y\in s}\sum_g\norm[\big]{
  \bigl((A_{g(x)}^x-A_{g(y)}^y)\otimes\sqrt{G_g^{\mathsf T}}\bigr)
  \ket{\psi_\rho}}^2\notag\\
  \le&
  \frac{36\varepsilon+3\lambda(2\varepsilon(G)+24\varepsilon)}c
  \notag\\
  \le&\frac{6\lambda}c\varepsilon(G)+\frac{108}c\varepsilon
  <\frac1{64}\varepsilon(G).
  \label{eq:filter-var}
\end{align}
The final lines use $\lambda\le1$, $c\ge1/2$, $\lambda/c\le1/512$, and the assumption $\varepsilon\le2^{-20}\varepsilon(G)$.

Similarly, projectivity and the SDP constraint $0\le Y-A_g\le I$ give
\begin{align*}
  \E_x(A_{g(x)}^x-Y)^2 &= A_g-A_g^2+(Y-A_g)^2 \le (A_g-A_g^2) + (Y-A_g).
\end{align*}
Together with \cref{eq:filter-var,eq:decoder-filter-gap}, this yields  
\begin{align*}
  &\E_x\sum_g\norm[\big]{
  \bigl((A_{g(x)}^x-Y)\otimes\sqrt{G_g^{\mathsf T}}\bigr)
  \ket{\psi_\rho}}^2\\
  \le&\sum_g\langle\psi_\rho|
  \bigl(A_g-A_g^2+Y-A_g\bigr)
  \otimes G_g^{\mathsf T}\ket{\psi_\rho}\\
  \le&\sum_g\langle\psi_\rho|
  (A_g-A_g^2)\otimes G_g^{\mathsf T}\ket{\psi_\rho}
  +\varepsilon(G)-\Tr\rho F\\
  <&\left(\frac1{64}+\frac{\sqrt8}{1024}\right)\varepsilon(G)
  <\frac1{16}\varepsilon(G),
\end{align*}
or equivalently,
\begin{equation*}
  F\otimes\sqrt{G_g^{\mathsf T}}
  \approx_{\varepsilon(G)/16}
  (I-A_{g(x)}^x)\otimes\sqrt{G_g^{\mathsf T}}.
\end{equation*}
Moreover, 
\begin{align*}
  \E_x\sum_g\norm[\big]{
  (F\otimes\sqrt{G_g^{\mathsf T}})\ket{\psi_\rho}}^2
  &=\Tr\rho F^2
  =\norm[\big]{(F\otimes I)\ket{\psi_\rho}}^2,\\
  \E_x\sum_g\norm[\big]{
  \bigl((I-A_{g(x)}^x)\otimes\sqrt{G_g^{\mathsf T}}\bigr)
  \ket{\psi_\rho}}^2
  &=\varepsilon(G).
\end{align*}
Hence
\begin{equation*}
  \norm[\big]{(F\otimes I)\ket{\psi_\rho}}^2 \ge\frac9{16}\varepsilon(G)>\frac12\varepsilon(G).
\end{equation*}
This proves (i).

\paragraph{Proof of (ii).}
We first prove the following lemma, which is a state-dependent version of~\Cref{lem:commutator-bound}.
\begin{lemma}
\label{lem:commutator-bound-state}
For any finite dimensional symmetric projective strategy $\ket{\psi}=\ket{\psi_\rho}$, $A=\{A^x\}_x$, $B=\{B^s\}_s$, if
it passes the $(d,m,q)$ low-degree test with failure probability at most $\eps$, then
\begin{equation}
  \eps_{\comm}=\E_{x,y}\sum_{a,b}\norm{([A_a^x,A_b^y]\otimes I)\ket{\psi_\rho}}_2^2\leq 32\eps/c.\label{eq:commutator-bound-state}
\end{equation}
Equivalently, $A^x_aA^y_b\otimes I\approx_{32\eps/c}A^y_bA^x_a\otimes I$.
\end{lemma}
\begin{proof}
  The proof is essentially the same as~\Cref{lem:commutator-bound} in the state-dependent norm. We defer the proof to the appendix.
\end{proof}

Use $[A_a^x,F]=-[A_a^x,Y]$ and decompose
\begin{equation*}
  [A_a^x,Y]
  =[A_a^x,A_g]+A_a^x(Y-A_g)-(Y-A_g)A_a^x.
\end{equation*}
\begin{enumerate}
  \item For the first term, use $A_g=\E_y A_{g(y)}^y$ and Jensen's inequality,
  \begin{align*}
  \norm*{
    \bigl([A_a^x,A_g]\otimes\sqrt{G_g^{\mathsf T}}\bigr)
    \ket{\psi_\rho}
  }^2
  \le\E_y\norm*{
    \bigl([A_a^x,A_{g(y)}^y]\otimes
    \sqrt{G_g^{\mathsf T}}\bigr)\ket{\psi_\rho}
  }^2.
  \end{align*}
  Moreover,
    \begin{align*}
    \sum_g[A_a^x,A_{g(y)}^y]^*[A_a^x,A_{g(y)}^y]
    \otimes G_g^{\mathsf T}
    =&\sum_b[A_a^x,A_b^y]^*[A_a^x,A_b^y]
    \otimes\left(\sum_{g:g(y)=b}G_g\right)^{\mathsf T}\\
    =&\sum_b[A_a^x,A_b^y]^*[A_a^x,A_b^y]
    \otimes(G_b^y)^{\mathsf T}\\
    \le&\sum_b[A_a^x,A_b^y]^*[A_a^x,A_b^y]\otimes I.
  \end{align*}
  Together with \cref{lem:commutator-bound-state}, we obtain
  \begin{equation}\label{eq:commutator-bound-withG}
  [A_a^x,A_g]\otimes\sqrt{G_g^{\mathsf T}}
  \approx_{32\varepsilon/c}0.
  \end{equation}
  % or explicitly:
  % \begin{align*}
  %   \E_x\sum_{a,g}\langle\psi_\rho|
  %   [A_a^x,A_g]^*[A_a^x,A_g]\otimes G_g^{\mathsf T}
  %   |\psi_\rho\rangle
  %   \le {32\varepsilon}/c.
  % \end{align*}

\item For the second term,
  \begin{align*}
    \E_x\sum_{a,g}\bra{\psi_\rho}
    (Y-A_g)A_a^x(Y-A_g)\otimes G_g^{\mathsf T}
    \ket{\psi_\rho}\\
    =&\sum_g\bra{\psi_\rho}
    (Y-A_g)^2\otimes G_g^{\mathsf T}\ket{\psi_\rho}\\
    \le&\varepsilon(G)-\Tr\rho F.
  \end{align*}
  Recall that \Cref{eq:decoder-filter-gap} upper-bounds the last line.
  We have
  \begin{equation*}
  A_a^x(Y-A_g)\otimes\sqrt{G_g^{\mathsf T}}
  \approx_{\sqrt{8\varepsilon(G)\varepsilon}}0.
  \end{equation*}

\item For the third, $(Y-A_g)^2\le Y-A_g=I-A_g-F$ gives
  \begin{align*}
    &\E_x\sum_{a,g}\norm[\big]{
    \bigl((Y-A_g)A_a^x\otimes\sqrt{G_g^{\mathsf T}}\bigr)
    \ket{\psi_\rho}}^2\\
    \le&\E_{x,y}\sum_{a,g}\norm[\big]{
    \bigl((I-A_{g(y)}^y)A_a^x\otimes\sqrt{G_g^{\mathsf T}}\bigr)
    \ket{\psi_\rho}}^2-\E_x\sum_a
    \norm[\big]{(\sqrt F A_a^x\otimes I)\ket{\psi_\rho}}^2.
  \end{align*}

    For the first term above, since 
  \begin{equation*}
    (I-A_{g(y)}^y)A_a^x-A_a^x(I-A_{g(y)}^y)=[A_a^x,A_{g(y)}^y],
  \end{equation*}
  a direct result of \cref{eq:commutator-bound-withG} is
  \begin{equation*}
    (I-A_{g(y)}^y)A_a^x\otimes\sqrt{G_g^{\mathsf T}}
    \approx_{32\varepsilon/c}
    A_a^x(I-A_{g(y)}^y)\otimes\sqrt{G_g^{\mathsf T}}.
  \end{equation*}
    Moreover,
  \begin{align*}
    \E_{x,y}\sum_{a,g}\norm[\big]{
    \bigl(A_a^x(I-A_{g(y)}^y)\otimes\sqrt{G_g^{\mathsf T}}\bigr)
    \ket{\psi_\rho}}^2
    =&\E_y\sum_g\langle\psi_\rho|
    (I-A_{g(y)}^y)^2\otimes G_g^{\mathsf T}\ket{\psi_\rho}\\
    =&\E_y\sum_g\langle\psi_\rho|
    (I-A_{g(y)}^y)\otimes G_g^{\mathsf T}\ket{\psi_\rho}
    =\varepsilon(G).
  \end{align*}
  Hence the triangle inequality gives
  \begin{equation*}
    (I-A_{g(y)}^y)A_a^x\otimes\sqrt{G_g^{\mathsf T}}
    \approx_{\left(\sqrt{\varepsilon(G)}
    +\sqrt{\frac{32}c\varepsilon}\right)^2}0.
  \end{equation*}
  Since $c > 1/2$ and $\varepsilon\le 2^{-20}\varepsilon(G)$,
  \begin{equation*}
    \left(\sqrt{\varepsilon(G)} + \sqrt{\frac{32}c\varepsilon}\right)^2
    \le \varepsilon(G)+17\sqrt{\varepsilon(G)\varepsilon}.
  \end{equation*}
  Hence 
  \begin{equation*}
    (I-A_{g(y)}^y)A_a^x\otimes\sqrt{G_g^{\mathsf T}}
    \approx_{\varepsilon(G)+17\sqrt{\varepsilon(G)\varepsilon}}0.
  \end{equation*}
  
    For the second term $\sqrt F A_a^x\otimes I$, \cref{lem:almost-synchoronous} and $\norm{\sqrt F}_{\op}\le1$ give
  \begin{equation*}
    \sqrt F A_a^x\otimes I
    \approx_{4\varepsilon}\sqrt F\otimes(A_a^x)^{\mathsf T}.
  \end{equation*}
  On the right hand side, 
  \begin{align*}
    &\E_x\sum_a\norm[\big]{
    (\sqrt F\otimes(A_a^x)^{\mathsf T})\ket{\psi_\rho}}^2
    =\Tr\rho F\le\varepsilon(G).
  \end{align*}
  The inequality follows from \Cref{eq:decoder-filter-gap}.
  Let $u, v$ be vectors.
  Then Cauchy-Schwarz gives
  \begin{align*}
    \|u\|^2
    =&\|v+(u-v)\|^2\\
    =&\|v\|^2+\|u-v\|^2
    +2\operatorname{Re}\langle v,u-v\rangle\\
    \ge&\|v\|^2+\|u-v\|^2
    -2\|v\|\|u-v\|\\
    \ge&\|v\|^2-2\|v\|\|u-v\|.
  \end{align*}
  Substituting $u =(\sqrt F A_a^x\otimes I)\ket{\psi_\rho}$ and $v=(\sqrt F\otimes(A_a^x)^{\mathsf T})\ket{\psi_\rho}$, we get
  \begin{align*}
    \E_x\sum_a
    \norm[\big]{(\sqrt F A_a^x\otimes I)\ket{\psi_\rho}}^2
    \ge&\Tr\rho F
    -2\sqrt{\Tr\rho F}\sqrt{4\varepsilon}\\
    \ge&\Tr\rho F-4\sqrt{\varepsilon(G)\varepsilon}.
  \end{align*}
  The last line also follows from \cref{eq:decoder-filter-gap}.

  Hence apply \cref{eq:decoder-filter-gap} again, 
  \begin{align*}
    (Y-A_g)A_a^x\otimes\sqrt{G_g^{\mathsf T}}
    &\approx_{\bigl(\varepsilon(G)
    +17\sqrt{\varepsilon(G)\varepsilon}\bigr)
    -\bigl(\Tr\rho F
    -4\sqrt{\varepsilon(G)\varepsilon}\bigr)}
    0\\
    &\approx_{24\sqrt{\varepsilon(G)\varepsilon}} 0.
  \end{align*}
 
\end{enumerate}
Combining the three bounds by the squared triangle inequality gives
\begin{align*}
  \E_x\sum_a
  \norm[\big]{([A_a^x,F]\otimes I)\ket{\psi_\rho}}^2
  \le& 3\left(
  \frac{32}c\varepsilon
  +\sqrt{8\varepsilon(G)\varepsilon}
  +24\sqrt{\varepsilon(G)\varepsilon}\right)\\
  \le&128\sqrt{\varepsilon(G)\varepsilon}.
\end{align*}
% where the last inequality uses $c\ge1/2$ and the assumption $\varepsilon\le2^{-20}\varepsilon(G)$ in the lemma.
Equivalently, 
\begin{equation*}
  [A_a^x,F]\otimes I
  \approx_{128\sqrt{\varepsilon(G)\varepsilon}}0.
\end{equation*}
This proves (ii).
\end{proof}

\subsection{Deriving linear soundness}
\label{sec:complete-strong-soundness}
\begin{proof}[Proof of \cref{thm:self-improvement}]
Let $0<t\le1$ be the threshold in \cref{lem:general-state-weak-soundness}.
We now prove the claimed bound \cref{eq:self-improvement}, that is,
\begin{equation*}
  \varepsilon(G)\le\frac{2^{20}}{t^2}\varepsilon.
\end{equation*}
The case $\varepsilon(G)=0$ is immediate. Otherwise, suppose for a
contradiction that $\varepsilon\le2^{-20}t^2\varepsilon(G)$, hence satisfying the assumption in \cref{lem:strong-consistency}.

Define a strategy with the PVMs unchanged, but sharing the filtered state
\begin{equation*}
  |\psi'\rangle:=\frac{(F\otimes I)\ket{\psi_\rho}}{\sqrt{\Tr\rho F^2}}.
\end{equation*}
Let $\varepsilon'$ be the rejection probability of the filtered strategy, that is,
\begin{equation*}
  2\varepsilon'
  =
  \E_s\E_{x\in s}\sum_a
  \norm{  
    (A_a^x\otimes I-I\otimes(B_a^{s,x})^{\mathsf T})\ket{\psi'}
  }^2.
\end{equation*}

Using the fact that
\begin{equation*}
  2\varepsilon
  =
  \E_s\E_{x\in s}\sum_a
  \norm{  
    (A_a^x\otimes I-I\otimes(B_a^{s,x})^{\mathsf T})\ket{\psi_\rho}
  }^2,
\end{equation*}
and
\begin{align*}
  &(A_a^x\otimes I-I\otimes(B_a^{s,x})^{\mathsf T})(F\otimes I)=[A_a^x,F]\otimes I
  +(F\otimes I)(A_a^x\otimes I-I\otimes(B_a^{s,x})^{\mathsf T}),
\end{align*}
we obtain
\begin{align*}
  2(\Tr\rho F^2)\varepsilon'
  &\le2\E_x\sum_a\Tr\bigl(\rho[A_a^x,F]^*[A_a^x,F]\bigr)
  +4\varepsilon.
\end{align*}
By (i) and (ii) in \cref{lem:strong-consistency} (\cref{eq:filter-mass-bound,eq:filter-commutator-bound}),
% $\Tr\rho F^2>\varepsilon(G)/2$, and $\E_x\sum_a\Tr\bigl(\rho[A_a^x,F]^*[A_a^x,F]\bigr) \le128\sqrt{\varepsilon(G)\varepsilon}$,
\begin{align*}
  \varepsilon' 
  \le\frac{128\sqrt{\varepsilon(G)\varepsilon}+2\varepsilon}{\Tr\rho F^2}
  &\le256\sqrt{\frac\varepsilon{\varepsilon(G)}}
  +4\frac\varepsilon{\varepsilon(G)} \le \left(\frac14+2^{-18}\right)t < t.
\end{align*}

On the other hand, for any POVM
$(\widetilde G_g)_g$, $Y\ge A_g$ gives
\begin{align*}
  1-\varepsilon'(\widetilde G)
  &=\sum_g\frac{\Tr(A_gF\rho^{1/2}\widetilde G_g^{\mathsf T}\rho^{1/2}F)}
  {\Tr\rho F^2}\\
  &\le\sum_g\frac{\Tr(YF\rho^{1/2}\widetilde G_g^{\mathsf T}\rho^{1/2}F)}
  {\Tr\rho F^2}\\
  &=\frac{\Tr(YF\rho F)}{\Tr\rho F^2}.
\end{align*}
Since $Y=I-F$, it follows that
\begin{align*}
  \varepsilon'(\widetilde G)
  &\ge\frac{\Tr(F\rho F)-\Tr(YF\rho F)}{\Tr\rho F^2}\\
  &=\frac{\Tr\rho F^3}{\Tr\rho F^2} \ge\frac{\Tr\rho F^2}{\Tr\rho F}\\
  &\ge\frac{\Tr\rho F^2}{\varepsilon(G)}.
\end{align*}
The second inequality above follows from Cauchy--Schwarz and the third uses $\varepsilon(G)-\Tr\rho F=\sum_g\Tr K_g(Y-A_g)\ge0$.
By (i) in \cref{lem:strong-consistency} (\cref{eq:filter-mass-bound}),
\begin{equation*}
  \varepsilon'(\widetilde G) > \frac 12.
\end{equation*}
However, \cref{lem:general-state-weak-soundness} promises that there would be a $\widetilde G$ such that $\varepsilon'(\widetilde G) \le 1/2$, a contradiction, which proves \cref{thm:self-improvement}.
\end{proof}

\begin{remark}[A polynomial POVM depending only on Bob's measurement]
\label{rmk:polyPOVM-depends-on-B}
We have shown that for every symmetric projective strategy $\mathsf S=(\ket{\psi},\{A^x\},\{B^s\}),$ there is a polynomial POVM $G$ (which depends only on the choice of $A$) such that
\begin{equation*}
  \varepsilon(G)\le C\varepsilon.
\end{equation*}
Actually, we can also prove that there exists a polynomial POVM that depends only on Bob's strategy and the strong-soundness inequality above using Minimax.
Consider the following game.
Fix Bob's strategy $\{B^s\}$.
Alice is able to choose $\ket{\psi}, \{A^x\}$ in $\mathsf S$ and hopes to achieve a large $\varepsilon(G) - C\varepsilon$ while Bob could choose $G = \{G_g\}$ to decrease $\varepsilon(G) - C\varepsilon$.

Applying the minimax theorem listed in \cite[Corollary~3.3, p.~174]{sionGeneralMinimax1958}, we have
\begin{align*}
  \min_G\sup_{\mathsf S}
  \bigl(\varepsilon(G)-C\varepsilon\bigr)
  =\sup_{\mathsf S}\min_G
  \bigl(\varepsilon(G)-C\varepsilon\bigr)\le0.
\end{align*}
We note that it is easy to verify that the game satisfies the constraints, so we omit the details here.
Let $\widetilde G := \arg\min_G\sup_{\mathsf S}\bigl(\varepsilon(G)-C\varepsilon\bigr)$.
Then clearly $\widetilde G$ depends only on the choice of $\{B^s\}$ and satisfies $\varepsilon(\widetilde G)\le C\varepsilon$.
\end{remark}

\section{Implications}
\label{sec:implications}

In this section we explain how \cref{thm:strong-soundness} supplies the
dimension-independent two-player low-degree soundness input needed in several
downstream constructions.
We focus on two families of applications.
First, we show how our theorem restores the low-degree soundness interface
needed in the hardness-of-approximation reductions of
Vidick~\cite{vidickThreePlayerEntangledXOR2016} and Natarajan and
Vidick~\cite{natarajanVidickRetracted2018}, which were affected by the
consolidation error identified in~\cite{vidickErratum2020}.
Second, we discuss applications that rely essentially on arbitrary-state
decoding on the provers' original spaces, namely logarithmic-question quantum
low-degree self-testing~\cite{natarajanVidickQuantumLowDegree2018} and
prover-efficient games for $\mathsf{AM}$~\cite{natarajanNirkheGamesPCP2024}.
Throughout this section, we write $\omega(H)$ and $\omega^*(H)$ for the
classical and finite-dimensional entangled values of a game $H$.

\subsection{Augmented test for composition}
\label{sec:nv-interface}

The hardness reductions in~\cite{vidickThreePlayerEntangledXOR2016} and
\cite{natarajanVidickRetracted2018}, as well as the quantum low-degree test
in~\cite{natarajanVidickQuantumLowDegree2018}, invoke the two-player
plane--point low-degree test as a black box through an interface stronger than
point consistency alone.
Specifically, \cite[Theorem~2]{natarajanVidickRetracted2018} and
\cite[Theorem~2.8]{natarajanVidickQuantumLowDegree2018} formulate the
low-degree soundness guarantee for a symmetric strategy (which is without loss
of generality for symmetric games by the standard one-qubit symmetrization
argument; see~\cite[Corollary~2.9]{natarajanVidickQuantumLowDegree2018}) and
require a global polynomial POVM $G$ on the original space satisfying three
bounds simultaneously: point consistency, whole-plane consistency, and
self-consistency.

In the three-player analysis of~\cite{vidickThreePlayerEntangledXOR2016},
self-consistency was deduced from a permutation-invariant tripartite state
using the third register~\cite[Claim~2.2]{vidickThreePlayerEntangledXOR2016}.
With only two players, however, passing the plane--point test does not by
itself imply self-consistency, even for a symmetric strategy.
To supply an explicit self-consistency guarantee, we use the following
\emph{augmented test}.

With probability $1/2$, run the $(d,m,q)$ plane--point test with uniformly
random player roles; with probability $1/2$, send the same uniformly random
point $x\in\F_q^m$ to both players and accept if and only if their answers agree.

The point questions carry the same label in both branches, so the provers
cannot distinguish which branch is executed.
This extra check preserves perfect classical completeness and leaves the
question and answer lengths unchanged.

\begin{proposition}[Black-box interface for composition]
  \label[proposition]{prop:nv-interface}% chktex 10
  Let $C$ be the absolute constant in \cref{thm:strong-soundness}.
  Fix $m\ge2$, $d\ge0$, and a finite field $\F_q$ with $q\ge\gamma d$.
  Suppose a symmetric finite-dimensional POVM strategy $(\omega,P,D)$ on
  $\mathcal H\otimes\mathcal H$ (with permutation-invariant state $\omega$,
  point measurements $P^x$, and plane measurements $D^s$) has rejection
  probability $\varepsilon$ in the augmented test.
  Then there exists a POVM $G={(G_g)}_{g\in\Poly_d(\F_q^m)}$ on $\mathcal H$
  such that
  \begin{align*}
    1-\E_x\sum_g\langle P^x_{g(x)},G_g\rangle_\omega
      &\le 2C\varepsilon,\\
    \E_s\sum_g\sum_{p\ne g|_s}
      \langle D^s_p,G_g\rangle_\omega
      &\le K\varepsilon,\\
    1-\sum_g\langle G_g,G_g\rangle_\omega
      &\le K\varepsilon,
  \end{align*}
  where $\langle U,V\rangle_\omega=\Tr(\omega(U\otimes V))$ and
  \begin{equation*}
    K=\frac{12(C+1)}{1-d/q}.
  \end{equation*}
\end{proposition}
\begin{proof}
  Let $\varepsilon_{\mathrm{pt\text{-}pl}}$ be the rejection probability of the
  plane--point branch and let
  \begin{equation*}
    \varepsilon_{\mathrm{sc}}
    =1-\E_x\sum_a\langle P^x_a,P^x_a\rangle_\omega
  \end{equation*}
  be the rejection probability of the point-consistency branch.
  By symmetry,
  \begin{equation*}
    \varepsilon
    =\tfrac12\varepsilon_{\mathrm{pt\text{-}pl}}
    +\tfrac12\varepsilon_{\mathrm{sc}},
  \end{equation*}
  so $\varepsilon_{\mathrm{pt\text{-}pl}}\le2\varepsilon$ and
  $\varepsilon_{\mathrm{sc}}\le2\varepsilon$.
  Applying \cref{thm:strong-soundness} to the plane--point branch yields a
  POVM $G$ on $\mathcal H$ satisfying
  $1-\E_x\sum_g\langle P^x_{g(x)},G_g\rangle_\omega\le2C\varepsilon$.

  To derive the remaining inequalities, purify $\omega$ to a unit vector
  $\ket{\psi}\in\mathcal H\otimes\mathcal H\otimes\mathcal H_E$, with all
  measurement operators acting trivially on $\mathcal H_E$.
  For POVMs $M={(M_a)}_a$ and $N={(N_a)}_a$ on $\mathcal H$ with the same
  finite outcome set, set
  \begin{equation*}
    \Delta(M,N)=1-\sum_a\langle M_a,N_a\rangle_\omega,\qquad
    b(M)=1-\sum_a\langle M_a^2,I\rangle_\omega.
  \end{equation*}
  By permutation invariance of $\omega$, we have $\Delta(M,N)=\Delta(N,M)$ and
  $b(N)=1-\sum_a\langle I,N_a^2\rangle_\omega$.
  Since $0\le M_a\le I$, we have $b(M)\ge0$, and expanding the squared norm
  gives
  \begin{equation*}
    2\Delta(M,N)
    =b(M)+b(N)
    +\sum_a\norm[\big]{(M_a\otimes I-I\otimes N_a)\ket{\psi}}^2.
  \end{equation*}
  For any four POVMs $X_0,X_1,X_2,X_3$ on $\mathcal H$, applying the squared
  triangle inequality with three terms to
  $\norm[\big]{(X_{0,a}\otimes I-I\otimes X_{3,a})\ket{\psi}}^2$ yields
  \begin{align*}
    2\Delta(X_0,X_3)
    &\le 3b(X_0)+3b(X_3)
      +3\sum_a\norm[\big]{(X_{0,a}\otimes I-I\otimes X_{1,a})\ket{\psi}}^2\\
    &\quad+3\sum_a\norm[\big]{(X_{2,a}\otimes I-I\otimes X_{1,a})\ket{\psi}}^2
      +3\sum_a\norm[\big]{(X_{2,a}\otimes I-I\otimes X_{3,a})\ket{\psi}}^2\\
    &\le 6\bigl(\Delta(X_0,X_1)+\Delta(X_2,X_1)+\Delta(X_2,X_3)\bigr),
  \end{align*}
  and hence
  \begin{equation*}
    \Delta(X_0,X_3)
    \le3\bigl(\Delta(X_0,X_1)+\Delta(X_2,X_1)+\Delta(X_2,X_3)\bigr).
  \end{equation*}

  For each plane $s$ and point $x\in s$, define the evaluated POVMs
  $D^{s,x}_a=\sum_{p:p(x)=a}D^s_p$ and $G^x_a=\sum_{g:g(x)=a}G_g$.
  Applying the three-step bound to $(D^{s,x},P^x,P^x,G^x)$ and averaging over
  a uniform plane $s$ and uniform $x\in s$ gives
  \begin{equation*}
    \E_{s,x}\Delta(D^{s,x},G^x)
    \le 3\bigl(\varepsilon_{\mathrm{pt\text{-}pl}}+\varepsilon_{\mathrm{sc}}
      +2C\varepsilon\bigr)
    \le (6C+12)\varepsilon.
  \end{equation*}
  On the other hand, \cref{lem:schwartz-zippel} gives
  $\Pr_{x\in s}[p(x)\ne g(x)]\ge1-d/q$ whenever $p\ne g|_s$, so
  \begin{equation*}
    \E_{s,x}\Delta(D^{s,x},G^x)
    =\E_s\sum_{g,p}\langle D^s_p,G_g\rangle_\omega
      \Pr_{x\in s}[p(x)\ne g(x)]
    \ge\bigl(1-d/q\bigr)\E_s\sum_g\sum_{p\ne g|_s}
      \langle D^s_p,G_g\rangle_\omega.
  \end{equation*}
  Dividing by $1-d/q$ proves the whole-plane bound.

  Similarly, applying the three-step bound to $(G^x,P^x,P^x,G^x)$ and using
  $\Delta(G^x,P^x)=\Delta(P^x,G^x)$ gives
  \begin{equation*}
    \E_x\Delta(G^x,G^x)
    \le 3\bigl(2C\varepsilon+\varepsilon_{\mathrm{sc}}+2C\varepsilon\bigr)
    \le (12C+6)\varepsilon.
  \end{equation*}
  By the multivariate Schwartz--Zippel lemma, distinct polynomials
  $g,g'\in\Poly_d(\F_q^m)$ satisfy
  $\Pr_{x\in\F_q^m}[g(x)\ne g'(x)]\ge1-d/q$, so
  \begin{equation*}
    \E_x\Delta(G^x,G^x)
    =\sum_{g\ne g'}\langle G_g,G_{g'}\rangle_\omega
      \Pr_{x\in\F_q^m}[g(x)\ne g'(x)]
    \ge\bigl(1-d/q\bigr)
      \left(1-\sum_g\langle G_g,G_g\rangle_\omega\right).
  \end{equation*}
  Dividing by $1-d/q$ completes the proof.
\end{proof}

% In \cref{prop:nv-interface}, the constant $K$ is absolute under
% $q\ge\gamma d$, and all three consistency bounds scale linearly with
% $\varepsilon$ without depending on $m$, $d$, or the Hilbert-space dimension.
The decoded measurement $G$ need not be projective to serve in the downstream
reductions below, and the non-symmetric strategy version follows immediately by
symmetrizing the strategy with a one-qubit ancilla as
in~\cite[Corollary~2.9]{natarajanVidickQuantumLowDegree2018}.

\subsection{NP-hardness for entangled nonlocal games}
\label{sec:np-hardness}

The erratum~\cite{vidickErratum2020} locates the flaw
in~\cite{vidickThreePlayerEntangledXOR2016} (and consequently in the retracted
paper~\cite{natarajanVidickRetracted2018}) in the consolidation step of the
inductive proof of the low-degree test, and explains that the subsequent
hardness reductions remain valid once the required dimension-independent
low-degree theorem is supplied.
Replacing \cite[Theorem~3.1]{vidickThreePlayerEntangledXOR2016} and
\cite[Theorem~2]{natarajanVidickRetracted2018} by \cref{prop:nv-interface}
plugs directly into the three intact stages of those reductions.
The three stages can be viewed as the quantum analogues of the original PCP
theorem
reductions~\cite{aroraProbabilisticChecking1998,aroraProofVerification1998}.

\begin{enumerate}
  \item \emph{Two-level low-degree self-composition.}
    The variable-substitution construction and two-level test
    \cite[Sections~3.1.2 and~6.6]{vidickThreePlayerEntangledXOR2016} decode an
    inner degree-$d'$ polynomial on each outer plane $s$ first (where
    $d'=m'=2\lceil\log(d+1)\rceil$) and then decode the outer polynomial on
    $\F_q^m$ of degree at most $dd'$.
    \Cref{prop:nv-interface} supplies the point consistency, whole-plane
    consistency, and self-consistency needed to chain the inner and outer
    decoding steps with two players.

  \item \emph{Checking a 3-SAT assignment.}
    The low-degree extension and degree-$4$ curve checks
    \cite[Sections~3.2 and~7.1]{vidickThreePlayerEntangledXOR2016} use the
    composed low-degree test as a black box together with polynomial identity
    bounds along sampled curves.
    This yields a two-player projection game with $O(\log n)$-bit questions,
    $\operatorname{poly}(\log\log n)$-bit answers, and a constant soundness
    gap, recovering \cite[Theorem~15]{natarajanVidickRetracted2018}.

  \item \emph{Constant-size answers via oracularized QUADEQ.}
    The quadratic-equation encoding and oracularized linearity test in
    \cite[Section~4 and Figure~2]{natarajanVidickRetracted2018} rely on the
    independent two-prover linearity test of~\cite{natarajanVidickLinearity2017}
    and do not invoke the flawed consolidation lemma.
    For outer answers of length $L=\operatorname{poly}(\log\log n)$, the
    quadratic-equation test adds $\operatorname{poly}(L)=o(\log n)$ question
    bits and reduces the answers to two bits for one player and one bit for
    the other, recovering \cite[Corollary~16]{natarajanVidickRetracted2018}.
\end{enumerate}

Combining \cref{prop:nv-interface} with these reductions restores the
constant-gap NP-hardness results originally targeted
in~\cite{natarajanVidickRetracted2018} and
\cite{vidickThreePlayerEntangledXOR2016}.
We state the resulting hardness statements below, referring
to~\cite{vidickThreePlayerEntangledXOR2016,natarajanVidickRetracted2018}.

\begin{theorem}[Recovered constant-gap NP-hardness]
  \label{thm:recovered-np-hardness}
  There are absolute constants $\eta_*>0$ and $K_*>0$ and a polynomial-time
  reduction mapping each Boolean formula $\varphi$ of length $n$ to an
  explicitly represented two-player one-round projection game $H_\varphi$
  such that
  \begin{align*}
    \varphi\text{ satisfiable}
      &\quad\Longrightarrow\quad \omega(H_\varphi)=1,\\
    \varphi\text{ unsatisfiable}
      &\quad\Longrightarrow\quad \omega^*(H_\varphi)\le1-\eta_*.
  \end{align*}
  Each question has length at most $K_*\log(n+2)$ bits, one player answers
  with two bits, and the other answers with one bit.
  In the completeness case the strategy is classical and efficiently
  computable from a satisfying assignment.
\end{theorem}

Compared with the original local low-degree hypothesis
in~\cite{natarajanVidickRetracted2018}, our replacement improves the local
decoding error from $\operatorname{poly}(\varepsilon)$ to the linear bound
$K\varepsilon$, removes the $m$- and $\varepsilon$-dependence
from the local field requirement $q\ge(dm/\varepsilon)^c$ down to
$q\ge\gamma d$, and applies directly to arbitrary finite-dimensional POVMs
and mixed states.
In the complete composed PCP, however, the curve checks and degree inflation
$dd'$ still use a polylogarithmic field size, and measurement replacement and
the quadratic-equation gadget still introduce fixed polynomial losses, so the
asymptotic question length $O(\log n)$ and qualitative constant gap remain the
same.

Because the games $H_\varphi$ in \cref{thm:recovered-np-hardness} are
two-player projection games, applying the entangled parallel repetition
theorem of Dinur, Steurer, and
Vidick~\cite{dinurSteurerVidickParallel2015} amplifies the soundness error to
any fixed constant $s\in(0,1)$ using $O(\eta_*^{-c}\log(1/s))$ repetitions,
and scaling the same verifier to succinct instances recovers the inclusion
$\mathrm{NEXP}\subseteq\mathrm{MIP}^*(2,1)$ with constant answer size
\cite[Theorem~1]{natarajanVidickRetracted2018}.
Likewise, supplying \cref{prop:nv-interface} to the three-player XOR branch of
\cite[Section~4]{vidickThreePlayerEntangledXOR2016} (or composing the
amplified two-player projection games with H\aa{}stad's three-player noisy
long-code test) recovers optimal hardness of approximation for three-player
XOR games.

\begin{corollary}[Amplified projection games and three-player XOR games]
  \label[corollary]{cor:amplified-and-xor}% chktex 10
  \begin{enumerate}
    \item For every fixed $s\in(0,1)$, it is NP-hard to distinguish
      $\omega(H)=1$ from $\omega^*(H)\le s$ for explicitly represented
      two-player one-round projection games with $O_s(\log n)$-bit questions
      and $O_s(1)$-bit answers.
    \item For every fixed $\zeta\in(0,1/4)$, it is NP-hard to distinguish
      $\omega(H)\ge1-\zeta$ from $\omega^*(H)\le\tfrac12+\zeta$ for
      explicitly represented three-player XOR games with $O_\zeta(\log n)$-bit
      questions and one-bit answers.
      Equivalently, their entangled bias $2\omega^*(H)-1$ is NP-hard to
      approximate within any fixed multiplicative constant.
  \end{enumerate}
\end{corollary}

\subsection{Quantum low-degree self-testing with logarithmic questions}
\label{sec:quantum-self-testing}

Unlike the NP-hardness reductions above, self-testing applications require
decoding directly on an \emph{arbitrary} unknown shared state, because the
goal is to certify that the shared state itself is close to a target
maximally entangled state.
A soundness bound restricted to maximally entangled strategies cannot be
substituted here, since rounding a strategy to a maximally entangled state
does not produce a decoder on the original state.

In particular, the quantum low-degree test $\mathrm{Q\text{-}LOWDEG}^{(2)}$
of Natarajan and
Vidick~\cite[Theorem~3.2]{natarajanVidickQuantumLowDegree2018} executes
classical plane--point low-degree tests in the generalized Pauli $X$ and $Z$
bases over $\F_q$ together with commutation and generalized Magic Square tests
between the two bases.
Its soundness analysis~\cite[Section~4]{natarajanVidickQuantumLowDegree2018}
uses the two-player classical low-degree theorem strictly as a black box via
\cite[Theorem~2.8, Corollary~2.9, and
Theorem~2.10]{natarajanVidickQuantumLowDegree2018}, both in the initial
composed $X$- and $Z$-basis tests and on the combined $(2m+2)$-variable
commuting test in \cite[Section~4.3]{natarajanVidickQuantumLowDegree2018}.

\Cref{prop:nv-interface} provides the exact arbitrary-state whole-plane and
self-consistency guarantees required by
\cite[Theorem~2.8 and Corollary~2.9]{natarajanVidickQuantumLowDegree2018},
with linear error $K\varepsilon$ and field requirement
$q\ge\gamma d$ independent of $m$ and $\varepsilon$.
Replacing the retracted classical low-degree input by \cref{prop:nv-interface}
(augmenting each classical low-degree subtest with the point-consistency
check) therefore restores the target parameters of
\cite[Theorem~3.2]{natarajanVidickQuantumLowDegree2018} for testing $N$
qudits of dimension $q=\operatorname{poly}(\log N)$ in the maximally
entangled state, namely
\begin{equation*}
  Q(N)=O_\delta(\log N),\qquad
  A(N)=\operatorname{poly}_\delta(\log\log N),
\end{equation*}
with a robustness threshold $\eta(\delta)>0$ independent of $N$ (and
consequently compact robust dimension witnesses certifying $\Omega(q^N)$-level
entanglement with logarithmic questions).
Because the subsequent Pauli analysis still incurs polynomial losses in
$\varepsilon$ and $d/q$, linear classical decoding does not make the final
state-distance bound linear, and completing the full reconstruction requires
verifying the composed-test and Pauli interfaces of
\cite[Section~4]{natarajanVidickQuantumLowDegree2018} with the augmented
subtests; we leave that verification to future work.
We also emphasize that replacing the classical low-degree input does not
repair the separate energy-amplification normalization error in the
QMA-hardness claim of~\cite{natarajanVidickQuantumLowDegree2018} identified by
Natarajan and Nirkhe~\cite[Section~4]{natarajanNirkheGamesPCP2024}.

\subsection{Question size reduction for other entangled games}
\label{sec:am-application}

Natarajan and Nirkhe~\cite[Theorem~4]{natarajanNirkheGamesPCP2024} construct
nonlocal games for every language in $\mathsf{AM}$ with a constant
completeness--soundness gap, questions and answers of length
$\operatorname{poly}(\log n)$, and honest provers running in $\mathsf{BQP}^w$
with oracle access to Merlin's response function $w(r)$.
Their compiler uses introspection to certify internally sampled randomness,
followed by answer reduction based on probabilistically checkable proofs of
proximity (PCPPs).

Using \cref{thm:strong-soundness} removes the dimension dependence at the
classical low-degree decoding step, suggesting a natural target of two-player
one-round protocols for $\mathsf{AM}$ with
\begin{equation*}
  Q(n)=O(\log n),\qquad A(n)=O(1),
\end{equation*}
a constant completeness--soundness gap, and honest provers in
$\mathsf{BQP}^w$.
Achieving this bound requires two additional interfaces beyond classical
low-degree decoding, namely the logarithmic-question Pauli self-test for
introspection discussed in \cref{sec:quantum-self-testing} and a composable
constant-gap answer reduction that adds only $O(\log n)$ question bits while
preserving $\mathsf{BQP}^w$ honest strategies.
Establishing this logarithmic-communication protocol for $\mathsf{AM}$
therefore remains an interesting direction enabled by our replacement.

A closely related bottleneck is highlighted in the same
survey~\cite[Sections~1.4 and~2.2]{natarajanNirkheGamesPCP2024} regarding the
question length of succinct $\mathrm{MIP}^*=\mathrm{RE}$ protocols.
Natarajan and Zhang~\cite{natarajanZhangQuantumFreeGames2023} established
$\mathrm{MIP}^*=\mathrm{RE}$ with $\operatorname{poly}(\log n)$-bit
communication, and Fu, Mastel, and
Zhang~\cite{fuMastelZhangSuccinctPzk2025} extended this compression framework
to succinct perfect zero-knowledge $\mathrm{MIP}^*$ protocols with
$\operatorname{poly}(\log n)$-bit questions and $O(1)$-bit answers.
As remarked in~\cite[Sections~1.4 and~2.2]{natarajanNirkheGamesPCP2024}, the
gap between $\operatorname{poly}(\log n)$-bit and $O(\log n)$-bit questions
in these introspection-based protocols stems directly from the
$\operatorname{poly}(m)$ error dependence of the low individual-degree
test~\cite{jiQuantumSoundnessClassical2020}, and closing it requires a
dimension-independent replacement for that classical low-degree input.
While the algebraic construction of~\cite{fuYuZhangZhaoLinMipRe2026} achieves
$O(\log n)$-bit questions for plain $\mathrm{MIP}^*=\mathrm{RE}$ without
introspection, compression-based protocols such as succinct perfect
zero-knowledge $\mathrm{MIP}^*$~\cite{fuMastelZhangSuccinctPzk2025} continue
to rely on arbitrary-state quantum low-degree self-testing.
Together with the self-testing reconstruction in
\cref{sec:quantum-self-testing}, \cref{thm:strong-soundness} supplies the
missing dimension-independent low-degree soundness input toward closing this
polylogarithmic-versus-logarithmic question gap.

\section*{AI usage}
The main results of the paper were developed with ChatGPT-5.6 Sol and ChatGPT 6-Astra through several rounds of interaction. The authors digested and improved the proof exposition with the help of GPT and Claude models. Gemini Neon is used to improve the writing of the paper.
\appendix

\section{The exact case of the decomposition lemma}
\label{app:exact-decomposition}

For intuition in this section we give a succinct proof of the exact case of Lemma~\ref{lem:near-idempotent-decomposition}.

\begin{lemma}[Exact decomposition]
\label{lem:exact-decomposition}
Let $\Phi$ be a mixed-unitary channel on
$\mathcal B(\mathcal H)$, where $\mathcal H$ is
finite-dimensional, and suppose that $\Phi^2=\Phi$.
Define
\[
  \mathcal E(Z)
  =\frac12\langle Z,(\Id-\Phi)Z\rangle_\tau.
\]
Then there exist mutually orthogonal nonzero projections
$\Lambda_1,\ldots,\Lambda_N$ such that
\[
  \sum_i\Lambda_i=I,
  \qquad
  \mathcal E(\Lambda_i)=0,
\]
and, for every $i$ and every
$Z=\Lambda_iZ\Lambda_i$,
\begin{equation}
\label{eq:exact-local-gap}
  \left\|
    Z-\frac{\tau(Z)}{\tau(\Lambda_i)}\Lambda_i
  \right\|_\tau^2
  =2\mathcal E(Z).
\end{equation}
\end{lemma}

\begin{proof}
Write
\[
  \Phi(Z)=\sum_j p_jU_jZU_j^*,
\]
where the $U_j$ are unitaries and $p_j>0$ sum to
one. Since
\[
  \|Z\|_\tau^2-\operatorname{Re}
       \langle Z,\Phi(Z)\rangle_\tau
  =\frac12\sum_jp_j\|[U_j,Z]\|_\tau^2,
\]
the fixed-point space of $\Phi$ is precisely the
commutant
\[
  \mathcal N=\{U_j:j\}'.
\]
By idempotence, $\Phi$ is a projection onto
$\mathcal N$. It is trace-preserving and
$\mathcal N$-bimodular, hence is the
trace-preserving conditional expectation onto
$\mathcal N$. In particular, it is the orthogonal
projection onto $\mathcal N$ in $L_2(\tau)$.

Choose a complete family of mutually orthogonal
minimal projections
$\Lambda_1,\ldots,\Lambda_N$ in $\mathcal N$.
Since $\Phi(\Lambda_i)=\Lambda_i$, we have
$\mathcal E(\Lambda_i)=0$.

Now fix $Z=\Lambda_iZ\Lambda_i$.
By bimodularity,
\[
  \Phi(Z)=\Lambda_i\Phi(Z)\Lambda_i.
\]
Since $\Lambda_i$ is minimal in $\mathcal N$,
we have
$\Lambda_i\mathcal N\Lambda_i
  =\mathbb C\Lambda_i$.
Consequently, $\Phi(Z)=c\Lambda_i$ for some
scalar $c$. Trace preservation gives
\[
  c=\frac{\tau(Z)}{\tau(\Lambda_i)}.
\]
Finally, since $\Phi$ is an orthogonal
projection on $L_2(\tau)$,
\[
\begin{aligned}
  2\mathcal E(Z)
  &=\langle Z,(\Id-\Phi)Z\rangle_\tau\\
  &=\|Z-\Phi(Z)\|_\tau^2\\
  &=\left\|
    Z-\frac{\tau(Z)}{\tau(\Lambda_i)}\Lambda_i
    \right\|_\tau^2,
\end{aligned}
\]
as required.
\end{proof}

\section{Omitted Proofs}

\subsection{Proof of Plane-vs-Point Decoding}

We derive \cref{lem:classical-correction} in this section.
The first step of the proof stems from an adapted version of the line-versus-point correction theorem of Friedl and Sudan~\cite[Theorem~7]{friedlSomeImprovementsTotal2013}, which is listed below.

\begin{theorem}[Line-versus-point correction]\label{thm:friedl-sudan}
  For every $\delta_0>0$, there is a constant $C_{\mathrm{FS}}(\delta_0)>0$ with the
  following property.
  Let $m,d\ge1$, and $\F_q$ be a finite field with
  $q\ge C_{\mathrm{FS}}(\delta_0)d$.
  Given a function $f:\F_q^m\to\F_q$ and polynomials $p_{x,h}\in\Poly_d(\F_q)$
  on the affine line defined by each $x,h\in\F_q^m$, define the
  line-versus-point rejection by
  \begin{equation*}
    \delta_{\lineerr}(f)
    :=\E_{x,h\in\F_q^m}\Pr_{z\in\F_q}\bigl[p_{x,h}(z)\ne f(x+zh)\bigr].
  \end{equation*}
  If $\delta_{\lineerr}(f)\le1/8-\delta_0$, then there is a polynomial
  $g\in\Poly_d(\F_q^m)$ such that
  \begin{equation*}
    \dist(f,g)\le2\delta_{\lineerr}(f).
  \end{equation*}
\end{theorem}

We are now ready to prove \cref{lem:classical-correction}.

\begin{proof}[Proof of \cref{lem:classical-correction}]
For each affine line $\ell\subseteq \F_q^m$,
choose a polynomial $p_\ell\in \Poly_d(\ell)$ minimizing disagreement with $f|_\ell$, and put
\begin{equation*}
  \varepsilon_{\lineerr}(f)
  :=\E_\ell\Pr_{x\in\ell}[f(x)\ne p_\ell(x)].
\end{equation*}

As shown before, the classical plane-vs-point error is defined similarly.
Specifically,
\begin{equation*}
  \varepsilon_{\plane}(f):=\E_s\Pr_{x\in s}[f(x)\ne r_s(x)]
\end{equation*}
where $r_s\in\Poly_d(s)$ minimizes disagreement with $f|_s$ on affine plane $s$.

Since sampling $\ell\subseteq s$ uniformly for uniform $s$ is equivalent to sampling a line $\ell$, and sampling $x\in \ell$ for uniform $\ell\subseteq s$ is equivalent to sampling $x\in s$, we have
\begin{align*}
  \varepsilon_{\lineerr}(f)
  &=\E_s\E_{\ell\subseteq s}
    \Pr_{x\in\ell}[f(x)\ne p_\ell(x)]\\
  &\le\E_s\E_{\ell\subseteq s}
    \Pr_{x\in\ell}[f(x)\ne r_s(x)]\\
  &=\E_s\Pr_{x\in s}[f(x)\ne r_s(x)]
    =\varepsilon_{\plane}(f).
\end{align*}

To apply \cref{thm:friedl-sudan}, define
\begin{equation*}
  p_{x,h}(z):=
  \begin{cases}
    p_{x+\F_q h}(x+zh),&h\ne0,\\
    f(x),&h=0,
  \end{cases}
\end{equation*}
where $\mathbb F_q h:=\{zh:z\in\mathbb F_q\}$.
It is easy to verify that $p_{x,h}\in \Poly_d(\F_q)$; moreover, $x+\F_q h$ is uniform conditional on $h\ne 0$, which has probability $1-q^{-m}$.
Thus we may rewrite the rejection probability from \cref{thm:friedl-sudan} as
\begin{align*}
  \delta_{\lineerr}(f)
  &=\Pr_{x,h,z}[p_{x,h}(z)\ne f(x+zh)]\\
  &=(1-q^{-m})\varepsilon_{\lineerr}(f)
    \le\varepsilon_{\plane}(f).
\end{align*}

Assume for now that $d\ge 1$.
If $\varepsilon_{\plane}(f)\le1/8 - \delta_0 = 1/16$,
applying \cref{thm:friedl-sudan} with $\delta_0=1/16$ gives a polynomial $g\in\Poly_d(\F_q^m)$ satisfying
\begin{equation*}
  \dist(f,g)\le2\delta_{\lineerr}(f)
  \le2\varepsilon_{\plane}(f).
\end{equation*}

On the other hand, if $\varepsilon_{\plane}(f)> 1/16$, any polynomial
$g\in\Poly_d(\F_q^m)$ satisfies
\begin{equation*}
  \dist(f,g)\le1\le\delta_0^{-1}\varepsilon_{\plane}(f).
\end{equation*}

For $d=0$, the polynomial $r_s$ is constant.
For independent uniform $x,y\in s$, if $f(x)\ne f(y)$, at least one of
$f(x)$ and $f(y)$ differs from this constant.
By the union bound and \cref{eq:plane-point-pair-law},
\begin{align*}
  c\Pr_{x,y\in\F_q^m}[f(x)\ne f(y)]
  &=\E_s\Pr_{x,y\in s}[f(x)\ne f(y)]\\
  &\le2\E_s\Pr_{x\in s}[f(x)\ne r_s(x)]\\
  &=2\varepsilon_{\plane}(f).
\end{align*}
Hence some constant polynomial $g$ satisfies
\begin{equation*}
  \dist(f,g)
  \le\Pr_{x,y\in\F_q^m}[f(x)\ne f(y)]
  \le\frac{2}{c}\varepsilon_{\plane}(f)
  \le\frac83\varepsilon_{\plane}(f).
\end{equation*}
% where the last inequality uses $c\ge3/4$.

Overall, for each $f$, define $\Dec(f)$ according to the parameter choice; the preceding bounds show that there is a constant $C_1$ such that
\begin{equation*}
  \dist(f,\Dec(f))\le C_1\varepsilon_{\plane}(f),
\end{equation*}
which proves the lemma.
\end{proof}

\subsection{Proof of Bounding Commutators}

\begin{proof}[Proof of \cref{lem:commutator-bound-state}]
  
For $x,y\in s$, 
\begin{equation*}
  B_a^{s,x}B_b^{s,y}
  =\sum_{p:p(x)=a,\,p(y)=b}B_p^s
  =B_b^{s,y}B_a^{s,x}.
\end{equation*}
This leads to
\begin{align*}
  A_a^xA_b^y\otimes I
  \approx_{2\varepsilon}&A_a^x\otimes(B_b^{s,y})^{\mathsf T}\\
  \approx_{2\varepsilon}&
  I\otimes(B_a^{s,x}B_b^{s,y})^{\mathsf T}\\
  =&I\otimes(B_b^{s,y}B_a^{s,x})^{\mathsf T}\\
  \approx_{2\varepsilon}&A_b^y\otimes(B_a^{s,x})^{\mathsf T}\\
  \approx_{2\varepsilon}&A_b^yA_a^x\otimes I.
\end{align*}
For the first two substitutions, completeness gives
\begin{align*}
  &\sum_{a,b}\norm[\big]{
  (A_a^x\otimes I)
  (A_b^y\otimes I-I\otimes(B_b^{s,y})^{\mathsf T})
  \ket{\psi_\rho}}^2\\
  =&\sum_b\norm[\big]{
  (A_b^y\otimes I-I\otimes(B_b^{s,y})^{\mathsf T})
  \ket{\psi_\rho}}^2,\\
  &\sum_{a,b}\norm[\big]{
  (I\otimes(B_b^{s,y})^{\mathsf T})
  (A_a^x\otimes I-I\otimes(B_a^{s,x})^{\mathsf T})
  \ket{\psi_\rho}}^2\\
  =&\sum_a\norm[\big]{
  (A_a^x\otimes I-I\otimes(B_a^{s,x})^{\mathsf T})
  \ket{\psi_\rho}}^2.
\end{align*}
Exchanging $(x,a)$ and $(y,b)$ gives the corresponding identities for the
last two substitutions.
The triangle inequality combines these four comparisons with total squared
error at most $(4\sqrt{2\varepsilon})^2=32\varepsilon$.
Since $[A_a^x,A_b^x]=0$, \cref{lem:plane-sampling} then gives
\begin{equation*}
  A_a^xA_b^y\otimes I
  \approx_{32\varepsilon/c}A_b^yA_a^x\otimes I,
\end{equation*}
which completes the proof.
\end{proof}

\bibliographystyle{alpha}
\bibliography{ref}
\end{document}